\documentclass[11pt]{article}

\newif\ifanonymous
\anonymousfalse

\usepackage{fullpage}
\usepackage{graphicx}
\usepackage{complexity}
\usepackage{amsmath,amsthm,amssymb,amsfonts}
\usepackage{aliascnt}
\usepackage{xcolor}
\usepackage{paralist}
\usepackage{comment}
\usepackage{tikz}
\usepackage{booktabs}
\usepackage[style=alphabetic, sorting=nyt, natbib, backend=biber, backref=true, backrefstyle=none, maxnames=10, maxcitenames=5, maxalphanames=5]{biblatex}
\usetikzlibrary{arrows,automata,positioning,patterns.meta,decorations.pathreplacing}

\newclass{\prP}{prP}
\newclass{\prBPP}{prBPP}
\newclass{\prBPTIME}{prBPTIME}
\newclass{\prAM}{prAM}
\newclass{\prcoAM}{prcoAM}
\newclass{\TFZPP}{TFZPP}

\usepackage{hyperref}
\usepackage{cleveref}

\usepackage{etoolbox}
\makeatletter
\patchcmd{\l@section}{\addvspace{1.0em \@plus\p@}}{\addvspace{0.3em \@plus\p@}}{}{}
\makeatother

\newtheorem{theorem}{Theorem}
\newaliascnt{lemma}{theorem}
\newtheorem{lemma}[lemma]{Lemma}
\aliascntresetthe{lemma}
\newaliascnt{corollary}{theorem}
\newtheorem{corollary}[corollary]{Corollary}
\aliascntresetthe{corollary}
\newaliascnt{proposition}{theorem}
\newtheorem{proposition}[proposition]{Proposition}
\aliascntresetthe{proposition}
\newaliascnt{claim}{theorem}
\newtheorem{claim}[claim]{Claim}
\aliascntresetthe{claim}
\newaliascnt{fact}{theorem}
\newtheorem{fact}[fact]{Fact}
\aliascntresetthe{fact}
\theoremstyle{definition}
\newtheorem{definition}{Definition}
\newtheorem{conjecture}{Conjecture}
\theoremstyle{remark}
\newtheorem{remark}{Remark}

\usepackage{thmtools,thm-restate}

\DeclareMathOperator*{\Ex}{\mathbb{E}}
\newcommand{\Var}{\mathsf{Var}}
\newcommand{\Id}{\mathbb{I}}

\newcommand{\cH}{\mathcal{H}}
\newcommand{\YES}{\mathsf{YES}}
\newcommand{\NO}{\mathsf{NO}}

\newcommand{\CollisionAvoid}{\mathsf{CollisionAvoid}}

\newcommand{\Avoid}{\mathsf{Avoid}}
\newcommand{\kAvoid}[1]{{{#1}\text{-}\mathsf{Avoid}}}
\newcommand{\tPigeon}[1]{{{#1}\text{-}\mathsf{Pigeon}}}
\newcommand{\LossyPermutation}{\mathsf{LossyPermutation}}
\newcommand{\NonImage}{\textsf{NON-IMAGE}}
\newcommand{\NonCollision}{\textsf{NON-COLLISION}}
\newcommand{\zo}{\{0,1\}}
\newcommand{\Range}{\mathsf{Range}}

\newcommand{\cR}{\mathcal{R}}
\newcommand{\eps}{\varepsilon}
\newcommand{\Gen}{\mathsf{Gen}}

\title{Generalized Range Avoidance, Collision Avoidance, and Reductions}
\ifanonymous
    \author{}
\else
    \author{Jiatu Li\and Tianqi Yang}
\fi
\date{December 9, 2026}

\begin{document}

\pagestyle{empty}
\pagenumbering{roman}

\maketitle
\thispagestyle{empty}

\begin{abstract}
    The collision avoidance problem ($\mathsf{CollisionAvoid}$), introduced by Chung et al.~(ECCC TR23-193), is defined as follows: Given a circuit $C:\{0,1\}^n\to\{0,1\}^n$, a solution can be either $(0,y)$ for a string $y\notin\mathsf{Range}(C)$, or $(1,x)$ for a string $x\in\{0,1\}^n$ such that $|C^{-1}(C(x))|=1$. It is a variant of the \emph{range avoidance problem} ($\mathsf{Avoid}$) --- finding a string outside the range of a given stretching circuit --- that has recently been proposed and intensively studied for its applications to explicit constructions, circuit lower bounds, data-structure lower bounds, and cryptography.

    We answer a natural open problem of Chung et al.~(ECCC TR23-193) on reducibility between these two problems. Specifically:
    \begin{compactitem}
    \item There is an $\mathsf{FP}^{\mathsf{NP}}$ reduction from $\mathsf{CollisionAvoid}$ to $\mathsf{Avoid}$.
    \item Under standard cryptographic assumptions, there is a constant $\varepsilon>0$ such that there is no deterministic polynomial-time adaptive reduction from $\mathsf{CollisionAvoid}$ to $\mathsf{Avoid}$ that makes at most $L^\varepsilon$ queries on inputs of length $L$.
    \end{compactitem}
    Along the way, we define and study a natural problem called the \emph{generalized range avoidance problem} (${\kappa}\textrm{-}\mathsf{Avoid}$): Given a circuit $C:\{0,1\}^n\to\{0,1\}^{n-\kappa+1}$, a solution is a string $y\in\{0,1\}^{n-\kappa+1}$ such that $|C^{-1}(y)|<2^{\kappa}$. For $\kappa=0$, the problem is exactly $\mathsf{Avoid}$.

    To obtain the impossibility result, we show that any promise problem that is $k$-query adaptively reducible to $(\kappa\textrm{-})\mathsf{Avoid}$ in polynomial time is in $\mathsf{prBPTIME}[2^{O(k)}\cdot n^{O(1)}]$. This extends our understanding of the complexity of decision problems reducible to $\mathsf{Avoid}$, supplementing a (somewhat surprising) result of Ghentiyala, Li, and Stephens-Davidowitz (STOC'26) that $\mathsf{prBPP}^{\mathsf{Avoid}}\subseteq\mathsf{prAM}\cap\mathsf{prcoAM}$.

    As a byproduct of the positive result, we construct an explicit $t$-source zero-error disperser with each source having entropy at least $k$, of an arbitrary rate $\rho < 1$. The construction requires at most $\mathsf{polylog}(n)/k$ independent sources for any constant $\rho$.
\end{abstract}

\setcounter{tocdepth}{3}
\newpage 
\tableofcontents

\clearpage
\pagestyle{plain}
\pagenumbering{arabic}

\section{Introduction}

The \emph{range avoidance problem} ($\Avoid$) is a search problem defined by perhaps the simplest counting argument in computational complexity. 
\begin{quote}
Given a circuit $C:\zo^n\to\zo^{n+1}$, the task is to find a string $y\notin\Range(C)$. 
\end{quote}
Since $C$ has only $2^n$ inputs but $2^{n+1}$ possible outputs, at least half of the strings in the codomain are valid solutions. This puts the problem naturally in $\class{TF\Sigma_2^p}$, and in fact, in $\TFZPP^{\NP}$. 

The problem is a computational formalization of the dual weak pigeonhole principle, which has a long history in bounded arithmetic, proof complexity, and derandomization (see, e.g., \citep{Krajicek04,Jerabek04}). It was first introduced by \citet{KKMP21} as a natural example of a problem in the polynomial hierarchy of total functions that does not appear to lie in $\TFNP$. 

In a seminal work, \citet{Korten21} showed that the range avoidance problem captures many \emph{explicit construction problems} that have been studied separately. 
Specifically, \citet{Korten21} observed that for many combinatorial objects in complexity theory whose existence follows from a probabilistic argument (but with no efficient construction), the probabilistic existence proof can be viewed as an ``explicit decompression argument'': every \emph{bad} object has a short description with an efficient decoder that maps the short description back into the bad object. Examples of such objects include optimal extractors, truth tables with high circuit complexity, and rigid matrices. Explicitly constructing any such combinatorial object can be reduced to $\Avoid$ by simply finding an object not in the range of the decoder. This makes $\Avoid$ a \emph{single meta-problem} generalizing many interesting explicit construction problems.

Since \cite{KKMP21} and \cite{Korten21}, there has been a long sequence of work on the complexity of $\Avoid$ as well as its connections to circuit lower bounds and derandomization. Several non-trivial algorithms have been designed, with consequences for circuit lower bounds, pseudorandom generators, and cell-probe lower bounds (see, e.g., \cite{RSW22,GLW22,GGNS23,CHLR23,DBLP:journals/jacm/ChenHLR26,DBLP:conf/stoc/Li24,KP24,DBLP:conf/stoc/0001LL25,KPI25,HLZ26,GLS26,DBLP:journals/corr/abs-2607-09963}). On the other hand, it is known that $\Avoid$ does not have efficient deterministic, or even nondeterministic algorithms under plausible cryptographic assumptions \cite{ILW23,ChenLi24,RWZ26}. One may refer to \cite{Korten25Survey} for a comprehensive survey.

Motivated by the idea of classifying and understanding the complexity of explicit construction problems via meta-problems in \cite{Korten21}, researchers have defined several variants of $\Avoid$ and studied their connections to various aspects of complexity theory (see, e.g., \cite{CGLOSS24,LORS24,FIM25,FGJLRSY26}). For instance, \citet{CGLOSS24} introduced the \emph{collision avoidance problem} ($\CollisionAvoid$), defined as follows:
\begin{quote}
Given a length-preserving circuit $C: \zo^n \to \zo^n$, the problem accepts two types of solutions: either a string $y \notin \Range(C)$ (the $\NonImage$ case) or an input $x$ such that there is no $x' \neq x$ with $C(x') = C(x)$ (the $\NonCollision$ case). 
\end{quote}
\citet{CGLOSS24} introduced this problem as a length-preserving variant of $\Avoid$ that seems to be harder than the regular range avoidance problem. Indeed, it is easy to define a distribution which produces a valid answer to $\CollisionAvoid$ with probability at least $1/3$, putting the problem also in $\TFZPP^{\NP}$. However, although there is a simple single-query reduction from $\Avoid$ to $\CollisionAvoid$ (by adding a dummy input bit), they left open whether the converse holds even for $\FP^\NP$ reductions.

\subsection{Our Results}

In this paper, we introduce a natural variant of the collision avoidance problem and range avoidance problem. We call it the \emph{generalized range avoidance problem} ($\kAvoid{\kappa}$), where $\kAvoid{0}\equiv \Avoid$. The search problem captures the generalized dual weak pigeonhole principle: if there are $N$ pigeons flying into $2^{1-\kappa}\cdot N$ holes, there must be a hole with fewer than $2^{\kappa}$ pigeons. 

We consider the reducibility among $\Avoid$, $\CollisionAvoid$, and $\kAvoid{\kappa}$. On the positive side, we show that all three problems are equivalent under $\FP^\NP$ reductions. On the negative side, we show that there cannot exist a polynomial-time reduction from $\CollisionAvoid$ to $\Avoid$ with at most $L^{\Omega(1)}$ adaptive queries on input circuits of length $L$ under widely believed cryptographic assumptions such as the subexponential Quadratic Residuosity (QR) and Decisional Diffie-Hellman (DDH). The negative result holds even for reductions from $\CollisionAvoid$ to $\kAvoid{\kappa}$. These results together answer the relevant questions in \cite{CGLOSS24}. \footnote{These results fully resolve the existence of mapping reductions asked by \cite{CGLOSS24}. However, in terms of Turing reductions, the existence of polynomial-time reductions with $\poly(L)$ adaptive queries remains open.}

As a technical ingredient of the impossibility proof, we show that $\prP^{\Avoid[O(\log n)]} \subseteq \prBPP$\footnote{$\prP^{\Avoid[O(\log n)]}$ stands for the class of promise problems solvable by a polynomial-time algorithm with at most $O(\log n)$ adaptive queries to an $\Avoid$ oracle.}, which is of independent interest. This supplements a (somewhat surprising) result that $\prBPP^{\Avoid} \subseteq \prAM \cap \prcoAM$ due to \citet{GLS26}.

\paragraph{Generalized range avoidance.} The \emph{generalized pigeonhole principle} ($\tPigeon{t}$) states that any mapping from $(t-1)N+1$ pigeons to $N$ holes must have a hole with at least $t$ pigeons. This is a natural principle relevant to Ramsey theory as well as multi-collision hash functions in cryptography. Indeed, the corresponding search problem in $\TFNP$ has been studied by \citet{JLRX24} and \citet{BGS25}; in particular, it is used in \citet{JLRX24} as an intermediate step to refute (in the black-box setting) a conjecture of \citet{GP17}.

We define $\kAvoid{\kappa}$ as the search problem version of the \emph{dual} of the generalized weak pigeonhole principle (see also \Cref{sec:prelim:def})\footnote{$\kAvoid{\kappa}$ can be viewed as a special case of the \emph{non-uniform heavy avoid problem} (\cite[Definition 2.2]{LORS24}) with $m = n+\kappa-1$ and $\delta = 2^{1-n}$. However, \cite{LORS24} mostly focuses on the case when $m < n$ and much larger $\delta$. Hence, we use the new name \emph{generalized avoid} to emphasize the connection to the generalized weak pigeonhole principle.}: 
\begin{quote}
Given a circuit $C: \zo^n \to \zo^{n-\kappa+1}$, the task is to find a string $y \in \zo^{n-\kappa+1}$ in the codomain such that $|C^{-1}(y)| < 2^{\kappa}$. 
\end{quote}
Note that $\kAvoid{0}$ is exactly the same problem as $\Avoid$. As with $\Avoid$, a random string in the codomain is a valid answer with probability at least $1/2$, and subsequently, the problem is in $\TFZPP^\NP$ (and therefore also in $\class{TF\Sigma_2^p}$) as long as $\kappa = O(\log n)$.  

It can be observed that $\kAvoid{1}$ Karp reduces to $\CollisionAvoid$\footnote{For Karp reduction between search problems, we mean single-query polynomial-time reductions.}, and $\CollisionAvoid$ reduces to $\kAvoid{1}$ under $\FP^\NP$ reductions. Moreover, $\kAvoid{\kappa}$ Karp reduces to $\kAvoid{(\kappa+1)}$: for instance, to reduce $\Avoid$ to $\kAvoid{1}$, given a circuit $C: \zo^n \to \zo^{n+1}$, we construct $C': \zo^{n+1} \to \zo^{n+1}$ defined by $C'(x) = C(x_{\le n})$, where $x_{\le n}$ denotes the first $n$ bits of $x$. The correctness follows from the observation that each $y \in \zo^{n+1}$ has either $0$ or at least $2$ preimages under $C'$.

\paragraph{Positive results: $\FP^\NP$ reduction between the problems.} Our first result shows that all the problems defined above are reducible to each other with respect to $\FP^\NP$ reducibility. Specifically: 

\begin{theorem}[\Cref{thm: main}] \label{thm:intro-positive}
  Let $\kappa = \kappa(n)\ge 0$, $\kappa = O(\log n)$. Then there is a $1$-query $\FP^\NP$ reduction from $\kAvoid{\kappa}$ to $\Avoid$. Subsequently, $\Avoid$, $\CollisionAvoid$, $\kAvoid{O(\log n)}$ are equivalent over $\FP^\NP$ reductions. 
\end{theorem}

Note that our reduction makes only non-adaptive queries to the $\NP$ oracle. Indeed, the reduction from $\kAvoid{\kappa}$ to $\Avoid$ is a ``hitting set reduction'' in polynomial time: given an input circuit $C: \zo^n \to \zo^{n-\kappa+1}$ to $\kAvoid{\kappa}$, our reduction constructs a circuit $C': \zo^m \to \zo^{m+1}$ in polynomial time; then, given a solution $y$ to $\Avoid$ on $C'$, there is a polynomial-time algorithm that outputs a list of candidate answers $y_1, \dots, y_{\ell} \in \zo^{n-\kappa+1}$ such that at least one of them is a valid answer.

We provide two proofs of \Cref{thm:intro-positive} with essentially the same construction: a direct proof via pairwise-independent hash, and a more structural proof by constructing a pseudorandom primitive called \emph{$t$-source zero-error $k$-disperser} with an almost optimal parameters, which we believe is of independent interest. We include an informal statement of the disperser construction, and refer interested readers to Section \ref{sec:prelim:zero-error-dispersers} for the definitions, Theorem \ref{thm:t-source-disperser} for the construction, and Remark \ref{rem:comparison-GS} for a comparison to previous work.

\begin{theorem}[Theorem \ref{thm:t-source-disperser}] \label{thm:intro-t-source-disperser}
    For any sufficiently large $n$, entropy threshold $1 \le k \le n$, and target rate $0 < \rho < 1$, there is an explicit $t$-source zero-error $k$-disperser $D: (\zo^n)^t \to \zo^m$ with $t = O_{\rho}(\polylog(n)/k)$ and output length $m = \rho tk$.
\end{theorem}

\paragraph{Negative results: impossibility for polynomial-time reductions.} We then study the existence of $\FP$ reductions between the problems, specifically, whether $\CollisionAvoid \le_{\FP} \Avoid$. Although we do not resolve this question in full generality, we show (under standard cryptographic assumptions) that such reductions are not possible if the reductions only make $L^{\Omega(1)}$ \emph{adaptive} queries to the $\Avoid$ oracle, where $L$ is the length of the input circuit. 

\begin{theorem}[\Cref{cor: qr no reduction,cor: ddh no reduction}] \label{thm:intro-negative-white-box}
    Under either of the following standard assumptions, there is a constant $\eps > 0$ such that for any $\kappa = \kappa(n)$, $0\le \kappa < n$, there is no polynomial-time reduction from $\CollisionAvoid$ to $\kAvoid{\kappa}$ that makes at most $L^\eps$ queries on input circuits of length $L$:
    \begin{compactitem}
        \item subexponential quadratic residuosity (QR),
        \item subexponential Decisional Diffie-Hellman (DDH) and a standard number-theoretic conjecture on the density of safe primes (see Conjecture \ref{conj: safe prime density}).
    \end{compactitem}
\end{theorem}

In particular, the theorem rules out the existence of polynomial-time mapping reductions. Note that these assumptions are used for two instantiations of a cryptographic primitive called \emph{lossy permutation} (see Definition \ref{def:lossyperm}). We show that the lower bound holds if lossy permutations exist.

As mentioned above, these results together answer the open question posed in \cite{CGLOSS24} on reducibility from $\CollisionAvoid$ to $\Avoid$. We summarize the reductions among the search problems $\CollisionAvoid,\Avoid,\kAvoid{\kappa}$ in \Cref{fig:hierarchy}. Note that it remains an interesting open problem whether there exists a polynomial-time Turing reduction with $\poly(L)$ queries.

\begin{figure}
    \centering
    \begin{tikzpicture}[
        problem/.style={font=\small, inner sep=2pt},
        poly/.style={->, >=stealth, semithick},
        fpnp/.style={->, >=stealth, line width=1.4pt},
        newfpnp/.style={->, >=stealth, line width=1.4pt, blue},
        separation/.style={semithick, dashed, blue}
    ]
        \node[problem] (avoid) at (0,0) {$\Avoid$};
        \node[problem] (avoid1) at (2.4,0) {$\kAvoid{1}$};
        \node[problem] (avoid2) at (4.8,0) {$\kAvoid{2}$};
        \node[problem] (avoid3) at (7.2,0) {$\kAvoid{3}$};
        \node[problem] (avoid-dots) at (9.1,0) {$\cdots$};

        \node[problem] (collision) at (2.4,-1.15) {$\CollisionAvoid$};

        \draw[poly] (avoid) -- (avoid1);
        \draw[poly] (avoid1) -- (avoid2);
        \draw[poly] (avoid2) -- (avoid3);
        \draw[poly] (avoid3) -- (avoid-dots);

        \draw[poly] (avoid1) to[bend right=40] (collision);
        \draw[fpnp] (collision) to[bend right=40] (avoid1);

        \draw[newfpnp] (avoid1) to[out=145, in=32, looseness=0.95] (avoid);
        \draw[newfpnp] (avoid2) to[out=140, in=55, looseness=0.46] (avoid);
        \draw[newfpnp] (avoid3) to[out=138, in=78, looseness=0.42] (avoid);

        \draw[separation] (-0.8,-0.55) -- (9.7,-0.55);
        \node[anchor=north east, font=\scriptsize, blue, inner sep=3pt] at (9.7,-0.58)
            {$L^{\Omega(1)}$ queries for $L$-sized input circuits};
    \end{tikzpicture}
    \caption{Reductions among $\Avoid$, $\CollisionAvoid$, and $\kAvoid{\kappa}$. Thin arrows are $\FP$ reductions and bold arrows are $\FP^\NP$ reductions. New results are marked blue; see \Cref{thm:intro-positive,thm:intro-negative-white-box}.}
    \label{fig:hierarchy}
\end{figure}

\paragraph{A few queries to $\kAvoid{\kappa}$ do not help.} As a technical ingredient of our proof, we show that promise problems that admit a $k$-query polynomial-time reduction to $\Avoid$ (or even $\kAvoid{\kappa}$) are also in $\prBPTIME[2^{O(k)}\cdot n^{O(1)}]$. The following theorem is proved in \Cref{thm: adaptive-k}.\footnote{$\prP^{\kAvoid{\kappa}[k]}$ (and likewise $\P^{\kAvoid{\kappa}[k]}$) is defined as the class of promise problem that admits a $k$-query reduction to $\kAvoid{\kappa}$; the reduction must work for \emph{any} oracle that solves $\kAvoid{\kappa}[k]$ (see \Cref{sec: reduction to search problem}).}

\begin{theorem} \label{thm:intro-prBPP-Avoid}
    Let $\kappa = \kappa(n)$, $0\le \kappa < n$, and $k = k(n) \ge 1$. Then:
    \begin{align*}
        \prP^{\kAvoid{\kappa}[k]} \subseteq \prBPTIME[2^{O(k)} \cdot n^{O(1)}], && \P^{\kAvoid{\kappa}[k]} \subseteq \BPTIME[2^{O(k)} \cdot n^{O(1)}].
    \end{align*}
\end{theorem}

\begin{corollary} \label{cor:intro-prBPP-Avoid-poly}
    $\prP^{\Avoid[O(\log n)]} \subseteq \prBPP$, and $\P^{\Avoid[O(\log n)]} \subseteq \BPP$. 
\end{corollary}

\Cref{thm:intro-prBPP-Avoid} is nontrivial even for $\kappa=0$ (i.e.~reduction to $\Avoid$) and $k=1$. For $L\in\prP^{\Avoid[1]}$, the $\Avoid$ instance may stretch only one bit, so the trivial randomized algorithm (i.e.~outputting a random string) is correct with probability $1/2$, which may not suffice to decide $L$. 

Corollary \ref{cor:intro-prBPP-Avoid-poly} complements the recent result $\prBPP^{\Avoid} \subseteq \prAM \cap \prcoAM$ \cite{GLS26}. Our theorem gives an inclusion in a smaller complexity class, but it only holds for $O(\log n)$ queries and deterministic reductions (see \Cref{rem: randomized reduction robust}), whereas \cite{GLS26} works for $\poly(n)$ queries and randomized reduction. Nevertheless, we find this theorem interesting given that $\Avoid$ is unlikely in even $\FNP$ \cite{ILW23,ChenLi24,Ilango25,RWZ26}.\footnote{Note that while the result in \cite{GLS26} remains valid with $\Avoid$ replaced by $\CollisionAvoid$, the analogue of Corollary \ref{cor:intro-prBPP-Avoid-poly} does not. This distinction is crucial to the proof of Theorem \ref{thm:intro-negative-white-box}.}

Note that with one query to the $\Avoid$ oracle (or $\kAvoid{\kappa}$ since $\Avoid$ is mapping reducible to $\kAvoid{\kappa}$), a deterministic algorithm can construct a hard truth table \cite{Korten21} and instantiate a Nisan-Wigderson PRG with logarithmic seed length \cite{DBLP:journals/jcss/NisanW94,DBLP:conf/stoc/ImpagliazzoW97}. Hence, the converses of \Cref{thm:intro-prBPP-Avoid} and \Cref{cor:intro-prBPP-Avoid-poly} also hold and the inclusions are in fact equalities.

\subsection{Intuition}

\paragraph{Positive side.}
We start with the basic idea behind the proof of the $\FP^\NP$ reduction from $\kAvoid\kappa$ to $\Avoid$ (Theorem \ref{thm:intro-positive}). For simplicity, we assume $\kappa = 1$, which suffices to reduce $\CollisionAvoid$ to $\Avoid$ as there is a simple $\FP^\NP$ reduction from $\CollisionAvoid$ to $\kAvoid{1}$. 

Let $C: \zo^n \to \zo^n$ be an input circuit to $\kAvoid{1}$. To reduce the problem to $\Avoid$, we need to construct a length-expanding circuit $C': \zo^m \to \zo^{m+1}$. The most straight-forward attempt is the following: extract one bit from the input using a function $f: \zo^n \to \zo$ and let $C'(x) = C(x), f(x)$. If for each $y \in \zo^n$ with $|C^{-1}(y)| \ge 2$ there are two distinct $x_1, x_2 \in C^{-1}(y)$ with $f(x_1) \neq f(x_2)$, we are done since $y, 0$ and $y, 1$ are both in the range of $C'$. However, it is clear that such an $f$ is too good to exist.

Our main idea is to apply a direct product to $C$ before extracting the bit. Let $t \le \poly(n)$ be a parameter to be determined, we construct the circuit 
\begin{equation*}
    C'(x_1, \dots, x_t) := C(x_1), \dots, C(x_t), f(x).
\end{equation*}
We would like to show that if $y = y_1, y_2, \dots, y_t, b \notin \Range(C')$, then there exists an $1\le i \le t$ such that $|C^{-1}(y_i)| < 2$. The $\FP^\NP$ reduction then follows since we can use the $\NP$ oracle to verify which $y_i$ is the valid answer.

For readers familiar with extractors and dispersers, the condition is exactly saying that $f$ is a disperser on $t$ independent sources each having min-entropy at least $1$. In general, when reducing $\kAvoid{\kappa}$ to $\Avoid$, we need $f$ to output at least $(\kappa-1)t+1$ bits to make $C'$ expanding, and the range of $f$ need to span the whole output space whenever each source has min-entropy at least $\kappa$ (we call this a $t$-source zero-error $\kappa$-disperser, see Section \ref{sec:prelim:zero-error-dispersers} for the definitions). However, the rate of $f$ must be at least $(1-1/\kappa)$, which is larger than any known constructions of zero-error dispersers.

\smallskip\noindent\emph{Proof 1: Direct Construction (\Cref{sec: proof via disperser}).} We show how to construct dispersers with parameters above. The starting point of our construction is the $\eps$-covering hash families in \cite{DBLP:conf/approx/MekaRZ14}. In short, they constructed a function $D^{\mathsf{MRZ}}: \zo^d \times \zo^n \to \zo^m$ such that for any set $S \subseteq \zo^n$ with $|S| \ge 2^k$,
\begin{equation} \label{eq:seed-wise}
    \Pr_{s \gets \zo^d} [D^{\mathsf{MRZ}}(s, S) = \zo^m] \ge 1 - 2^{-m},
\end{equation}
where $k \ge m + \log m + c$ for some constant $c$. We call this a seed-wise seeded zero-error $(k,2^{-m})$-disperser to emphasize the perspective from dispersers. 

The disperser in \cite{DBLP:conf/approx/MekaRZ14} has nearly optimal rate\footnote{The rate of a disperser is defined as $m/k$, i.e., the number of extracted bits divided by the entropy of the source (here we ignore the entropy of the seed as it is short).}, but it requires a seed. To make it seedless, we further compose it with another two-source zero-error disperser that works for small entropy (e.g., the one in \cite{DBLP:journals/siamcomp/Cohen21}). Specifically, we first use a few sources, divided into two halves, and apply the two-source zero-error disperser with $d$ output bits. This gives $d$ output bits that are guaranteed to span over the whole space $\zo^d$. We then use these $d$ bits as the seed to the seeded zero-error disperser from \cite{DBLP:conf/approx/MekaRZ14}, treating the rest of the sources as a large source with min-entropy $k$. 

One technical issue is that the seed length of \cite{DBLP:conf/approx/MekaRZ14} is $d = O(m + \log n)$, so to output a seed, the two-source zero-error disperser needs $\Omega(m)$ sources, which significantly affect the final rate of the construction. Fortunately, we can reduce the seed length of \cite{DBLP:conf/approx/MekaRZ14} by taking a direct product to itself with \emph{shared} seed, where the correctness follows from a simple union bound. 

\smallskip\noindent\emph{Proof 2: Construction via Seeded $f$ (\Cref{sec:positive:direct}).} We also present a direct proof that bypass this issue. Instead of using a function $f$ with no seed, we define 
\[ 
C'(x_1,\dots,x_t,\sigma):=C(x_1),\dots,C(x_t),f(\sigma,x). 
\] 
That is, $C'$ takes a seed $\sigma$ (in addition to $x_1,\dots,x_t$) and uses it as the seed of $f$. As a result, it suffices to construct \emph{seeded} disperser with appropriate parameters. It can then be verified that if $t=\poly(n)$ is sufficiently large, a pairwise-independent hash function would satisfy the conditions. 

\paragraph{Negative side.}
To prove Theorem \ref{thm:intro-negative-white-box}, we define the promise problem (denoted $\LossyPermutation$): given a length-preserving circuit $C: \zo^n \to \zo^n$, distinguish the following two cases:
\begin{compactitem}
    \item[(\emph{Permutation}).] The circuit $C$ is a permutation.
    \item[(\emph{Lossy}).] Each $y \in \zo^n$ in the codomain has either $0$ or at least $2$ preimages.
\end{compactitem}

We first observe that $\LossyPermutation$ does not admit a probabilistic polynomial-time algorithm under standard cryptographic assumptions. Indeed, the hardness follows from the quadratic residuosity assumption using a construction of \emph{lossy trapdoor permutation} \cite{FGKRS13}, and the Decisional Diffie-Hellman assumption using a construction of \emph{lossy trapdoor function} \cite{PW08}.\footnote{Here we hide technical work, e.g., to ensure that the size of the domain is a power of $2$; see Section \ref{sec: non existence reductions} for details.} Moreover, $\LossyPermutation$ is single-query reducible to $\CollisionAvoid$: if $C$ is a permutation, each valid $\CollisionAvoid$ answer is of $\NonCollision$ type; and if $C$ is in lossy mode, each valid $\CollisionAvoid$ answer is of $\NonImage$ type. Therefore, if $\CollisionAvoid$ is $\FP$-reducible to $\Avoid$, $\LossyPermutation \in \prP^{\Avoid}$. 

However, the known upper bound $\prP^{\Avoid} \subseteq \prAM \cap \prcoAM$ from \cite{GLS26} is not enough to give us a contradiction: we cannot assume $\LossyPermutation\notin\prAM\cap\prcoAM$, as it is clear that $\LossyPermutation$ reduces to the Statistical Difference problem, which is known to be in $\SZK\subseteq\AM\cap\coAM$ \cite{Fortnow89,AH91,SV03}. Indeed, \cite{GLS26} proved that $\prP^{\CollisionAvoid} \subseteq \prAM \cap \prcoAM$. 

This motivates us to prove Theorem \ref{thm:intro-prBPP-Avoid}. With the stronger inclusion, if $\CollisionAvoid$ is reducible to $\Avoid$ in $O(\log n)$ queries, $\LossyPermutation \in \prP^{\Avoid[O(\log n)]} \subseteq \prBPP$, contradicting the cryptographic hardness. Assuming subexponential security of the cryptographic assumptions, $\LossyPermutation$ is also subexponentially hard, so applying Theorem \ref{thm:intro-prBPP-Avoid} with $k = n^{\eps'}$ for a suitable $\eps'$, we can further show that $O(n^{\eps})$ queries are not enough for the reduction. Since Theorem \ref{thm:intro-prBPP-Avoid} holds for $\kAvoid{\kappa}$, the impossibility also holds from $\CollisionAvoid$ to $\kAvoid{\kappa}$.

\paragraph{A simulation of $\prP^{\kAvoid{\kappa}[k]}$.}
It remains to prove Theorem \ref{thm:intro-prBPP-Avoid}. For simplicity, we only explain the intuition for a weaker simulation $\prP^{\Avoid[1]}\subseteq\prBPP$. 

Recall that $\Avoid$ admits a simple randomized algorithm with error at most $1/2$: given any circuit $C:\zo^n\to\zo^{n+1}$, output a uniformly random string $y\in\zo^{n+1}$. For a promise problem that is single-query reducible to $\Avoid$, a straightforward idea (call it algorithm $A$) is to sample a random $y$, treat it as the solution, and use the reduction to decide. However, assume: 
\begin{compactitem}
\item the circuit $C$ is injective (so exactly half of the strings of length $n+1$ are solutions); the reduction is correct when the answer to $\Avoid$ is valid; the reduction outputs \emph{exactly the opposite of the correct answer} when the answer to $\Avoid$ is invalid. 
\end{compactitem}
The algorithm $A$ accepts with probability $1/2$ on any input and cannot decide the promise problem. 

The key observation is that the algorithm above fails only when the reduction is \emph{highly biased towards the incorrect answer} given an incorrect answer $y\in\Range(C)$ to $\Avoid$. Therefore, if we also estimate the acceptance probability $q$ of the reduction given a random \emph{incorrect answer} ($y=C(u)$ for random $u\in\zo^n$), and compare it with the acceptance probability $p$ of $A$ ($y\in\zo^{n+1}$ uniform at random, including both correct and incorrect $y$'s), we could cancel out the contribution of incorrect $y$'s. Specifically, it can be verified that if the reduction is correct, then: 
\begin{compactitem}
\item For a YES-instance of the promise problem, $2p - q \ge 1$. 
\item For a NO-instance of the promise problem, $2p - q \le 0$.  
\end{compactitem}
(The coefficient $2$ occurs as at least half of the strings $y\in\zo^{n+1}$ are correct answers to the $\Avoid$ query.) We can then decide the promise problem by estimating $2p-q$ via random sampling. 

The generalization to $k$-queries for $k>1$ follows the same idea (i.e.~estimating acceptance probability over random string and incorrect answers for oracle queries). It requires a slightly more involved recursive algorithm, which incurs an exponential time overhead on the number of queries. 

\section{Preliminaries}

We assume basic familiarity with complexity theory and cryptography; see, e.g., \cite{Goldreich01,Goldreich04,Goldreich08,AB09} for references. Additional context about the range avoidance problem and complexity of explicit construction problems can be found in \cite{Korten25Survey} and references therein.

\smallskip\noindent\emph{Notation.} Let $x,y\in\zo^*$ be strings, we use $x\circ y$ to denote the concatenation of $x$ and $y$. We use $\log n$ to denote $\log_2 n$. We write $[M]:=\{0,1,\dots,M-1\}$, and identify $[2^n]$ with $\zo^n$ via binary representation.

\subsection{Reductions to a Total Search Problem}
\label{sec: reduction to search problem}

Recall that a search problem is defined by a relation $R\subseteq\zo^*\times\zo^*$. For any $x\in\zo^*$, a string $y$ is said to be a solution if $(x,y)\in R$. A search problem is said to be total if there is a solution for every input.   

\begin{definition}[$\FP$ reductions to search problems]
Let $R_1,R_2$ be search problems, we say that $R_1$ polynomial-time reduces to $R_2$, denoted $R_1\le_{\FP} R_2$, if there is a polynomial-time oracle algorithm $A^O(x)$ such that for any fixed oracle $O$ that solves $R_2$ (i.e.~$(z,O(z))\in R_2$ if $z$ has a solution) and any input $x\in\zo^*$ with a solution, $(x,A^{O}(x))\in R_1$. 
\end{definition}

This definition rules out reductions that work for a specific oracle. It can be verified that the definition is equivalent to the alternative definition: $R_1$ $\FP$-reduces to $R_2$ iff there is a polynomial-time algorithm $A$ making $R_2$-queries such that on any input $x$ to $R_1$ with an answer, if all $R_2$-queries are correctly answered, $A(x)$ outputs an answer to $x$. 

We can also define reductions from languages (or promise problems) to search problems accordingly. Let $R$ be a search problem and $k=k(n)\ge 1$. We define $\P^{R[k]}$ as the complexity class consisting of languages that are polynomial-time reducible to $R$ with at most $k(n)$ queries, and $\prP^{R[k]}$ for promise problems likewise. 

Similarly, we can define $\FP^\NP$ reductions, where the algorithm $A^{O}(x)$ is replaced by an algorithm with both an $O$- and a $\SAT$-oracle $A^{\SAT,O}(x)$. 

\subsection{Definition of Variants of Range Avoidance} \label{sec:prelim:def}

We first provide a formal definition of the search problems $\Avoid$, $\CollisionAvoid$, and $\kAvoid{\kappa}$, as well as some basic facts about them. The proof of the fact is left as an exercise. 

\begin{definition}\label{def:avoid}
The \emph{range avoidance problem} (denoted $\Avoid$) is defined as follows: given as input the description of a circuit $C : \{0,1\}^n \to \{0,1\}^{n+1}$, find a $y \in \{0,1\}^{n+1}$ such that $\forall x \in \{0,1\}^n : C(x) \neq y$. 
\end{definition}

\begin{definition}\label{def:collisionavoid}
The \emph{collision avoidance problem} (denoted $\CollisionAvoid$) is defined as follows: given as input the description of a circuit $C : \{0,1\}^n \to \{0,1\}^n$, output either:
\begin{compactenum}
    \item $(\NonImage, y)$, where $y \in \{0,1\}^n$ is not in the image of $C$; or
    \item $(\NonCollision, x)$, where $x \in \{0,1\}^n$ satisfies that $C(x) \neq C(x')$ for all $x' \neq x$.
\end{compactenum}
\end{definition}

\begin{definition}
    Let $\kappa=\kappa(n)\ge 0$. The \emph{generalized range avoidance problem} (denoted $\kAvoid{\kappa}$) is defined as follows: given as input the description of a circuit $C:\zo^n\to\zo^{n-\kappa+1}$, output a string $y\in\zo^{n-\kappa+1}$ such that $|C^{-1}(y)|< 2^\kappa$.
\end{definition}

\begin{fact}[basic facts of the search problems]\label{fact: basic facts}\leavevmode
    \begin{compactenum}
    \item\label{fact: in tfzpp} $\kAvoid{\kappa}$ and $\CollisionAvoid$ are in $\TFZPP^\NP$ for $\kappa = \kappa(n) \le O(\log n)$.
    \item\label{fact: avoid is 0-avoid} $\Avoid\equiv \kAvoid{0}$.
    \item\label{fact: collision reduces to multicollision} $\Avoid\le_\FP \CollisionAvoid\le_{\FP^\NP} \kAvoid{1}$.
    \item\label{fact: mutl collision avoid} For $\kappa\le\eta$, $\kAvoid{\kappa}\le_\FP\kAvoid{\eta}$.
    \end{compactenum}
\end{fact}

\subsection{Pairwise Independent Hash Functions}

Recall that a hash function family $\cH:\zo^n\to\zo^m$ is said to be \emph{pairwise-independent} if for every $x,y\in\zo^n$, $x\ne y$, and $u,v\in\zo^m$, over a random hash function $h\gets \cH$, $\Pr[h(x)=u\land h(y)=v]=1/2^{2m}$. We need a standard construction of pairwise independent hash functions. 

\begin{lemma}[{see, e.g., \cite[Problem 3.3]{Vadhan12}}]\label{prop: pairwise independence}
    For any $n,m\in\mathbb{N}$, there exists a family of pairwise-independent hash functions $\cH:\zo^n\to\zo^m$ with seed length $n+2m$. Moreover, the hash function is polynomial time computable given the $(n+2m)$-bit seed.
\end{lemma}

\subsection{Zero-Error Dispersers} \label{sec:prelim:zero-error-dispersers}

We refer the readers to \cite{Vadhan12} for definitions of extractors and dispersers. In this paper, we are mainly interested in \emph{zero-error} dispersers \cite{DBLP:journals/jacm/BarakKSSW10,DBLP:journals/rsa/GabizonS12}, which are dispersers with error $\eps = 0$.

\begin{definition}[Seeded zero-error dispersers]
    Let $D:\zo^d\times\zo^n\to\zo^m$. For notational convenience, we write $D_s(x) := D(s, x)$. For any set $S \subseteq \zo^n$ and $s\in\zo^d$, we write $D_s(S) := \{D_s(x) \mid x \in S\}$ be the range of $D_s$ over $S$.

    We call $D$ a \emph{seeded zero-error $k$-disperser} if, for every $S\subseteq\zo^n$ with $|S|\ge2^k$,
    \begin{equation*}
        \bigcup_{s \in \zo^d} D_s(S) = \zo^m.
    \end{equation*}
    We call $D$ a \emph{seed-wise seeded zero-error $(k,\eps)$-disperser} if, for every such $S$,
    \begin{equation*}
        \Pr_{s\gets\zo^d}[D_s(S)=\zo^m]\ge1-\eps,
    \end{equation*}
    where the seed $s$ is sampled uniformly at random.
\end{definition}

When it is clear from the context, we may drop ``seeded'' and call them (seed-wise) zero-error dispersers. It can be observed that a seed-wise zero-error $(k,\eps)$-disperser is also a zero-error $k$-disperser when $\eps < 1$.

Seed-wise zero-error $(k,\eps)$-dispersers have been explicitly studied in the literature under the name $\eps$-covering hash functions (see, in particular, \cite{DBLP:conf/approx/MekaRZ14}). We use the name ``seed-wise seeded zero-error disperser'' to emphasize its role as a stronger variant of zero-error dispersers. We will utilize this viewpoint to construct other zero-error dispersers. We will need the following covering hash functions constructed in \cite[Theorem 2]{DBLP:conf/approx/MekaRZ14}, rewritten in our terminology. 

\newcommand{\MRZ}{\mathsf{MRZ}}

\begin{lemma}[\cite{DBLP:conf/approx/MekaRZ14}] \label{lem:seeded-disperser}
    For every constant $c > 0$, there are $c_1, c_2 > 0$ such that the following holds. Let $n, m, k > 0$ be sufficiently large, $n \ge k \ge m + \log m + c_1$, there is an explicit seed-wise seeded zero-error $(k,2^{-cm})$-disperser $D^{\MRZ}_{n,m,k}: \zo^d \times \zo^n \to \zo^m$ with $d \le c_2 (m + \log n)$.\footnote{For explicitness, we mean the function $(1^n,1^m,1^k,s,x)\mapsto D^{\MRZ}_{n,m,k}(s,x)$ is computable in deterministic polynomial time. Note that  \cite[Theorem 2]{DBLP:conf/approx/MekaRZ14} only claims that each hash function from the family can be efficiently evaluated from a description of the function. However, it is clear from their proof that the family is efficiently samplable from uniformly random bits.}
\end{lemma}

We need to define zero-error dispersers with multiple sources. For a function $D:(\zo^n)^t\to\zo^m$ and $t$ sets $S_1,\ldots,S_t\subseteq\zo^n$, we write $D(S_1, \dots, S_t) := \{ D(x_1, \dots, x_t) \mid x_i \in S_i~\forall i \le t \}$.

\begin{definition}[$t$-source zero-error dispersers]
    A function $D:(\zo^n)^t\to\zo^m$ is a \emph{$t$-source zero-error
    $k$-disperser} if, for all subsets $S_1,\ldots,S_t\subseteq\zo^n$ with
    $|S_i|\ge2^k$ for every $1\le i\le t$, $D(S_1, \dots, S_t) = \zo^m$.
\end{definition}

We also define seeded $t$-source zero-error dispersers. For a function $D:\zo^d\times(\zo^n)^t\to\zo^m$, we write $D_s(x_1,\ldots,x_t):=D(s,x_1,\ldots,x_t)$, and similarly $D_s(S_1,\dots,S_t):=\{D_s(x_1,\dots,x_t)\mid x_i\in S_i~\forall i\le t\}$.  

\begin{definition}[seeded $t$-source zero-error dispersers]
    We call a seeded function $D:\zo^d\times(\zo^n)^t\to\zo^m$ a \emph{seeded $t$-source zero-error $k$-disperser} if for any $S_1,\ldots,S_t\subseteq\zo^n$ with $|S_i|\ge2^k$ and any $1\le i\le t$,
    \begin{equation*}
        \bigcup_{s \in \zo^d} D_s(S_1, \dots, S_t) = \zo^m.
    \end{equation*}
    We call it a \emph{seed-wise seeded $t$-source zero-error $(k,\eps)$-disperser} if
    \begin{equation*}
        \Pr_{s \gets \zo^d} \left[ D_s(S_1, \dots, S_t) = \zo^m \right] \ge 1-\eps.
    \end{equation*} 
\end{definition}

We will use the following explicit construction of a two-source zero-error disperser at polylogarithmic entropy due to \citet[Theorem~1.6]{DBLP:journals/siamcomp/Cohen21}. \footnote{Note that Theorem 1.6 of \cite{DBLP:journals/siamcomp/Cohen21} only claimed a construction with output length $k^{\Omega(1)}$. However, as noted in the remarks in the journal version of the paper, one may apply Corollary 5.12 of \cite{DBLP:journals/rsa/GabizonS12} to increase the output length to $\gamma k$.}

\newcommand{\Cohen}{\mathsf{Cohen}}

\begin{lemma}[\cite{DBLP:journals/siamcomp/Cohen21}] \label{lem:two-source-disperser}
    There are constants $c > 0$ and $\gamma > 0$ such that for sufficiently large $n$ and $k$ satisfying $(\log n)^c \le k \le n$, there is an explicit $2$-source zero-error $k$-disperser $D^{\Cohen}_{n,k}: \zo^n \times \zo^n \to \zo^{\lfloor \gamma k \rfloor}$.
\end{lemma}

\begin{corollary} \label{cor:t-source-disperser-cohen}
    Let $c, \gamma$ be the constants in Lemma \ref{lem:two-source-disperser}. For all sufficiently large $n$ and all positive integers $t, k$ satisfying $(\log (nt))^c \le kt \le nt$, there is an explicit $2t$-source zero-error $k$-disperser $D^{\Cohen}_{n,k,2t}: (\zo^n)^{2t} \to \zo^{\lfloor \gamma tk \rfloor}$.
\end{corollary}

\begin{proof}
    This follows from the $2$-source disperser in \Cref{lem:two-source-disperser} by merging the first $t$ sources as one source, and the last $t$ sources as another source.
\end{proof}

\section{\texorpdfstring{$\kAvoid{\kappa}\le_{\FP^\NP}\Avoid$}{κ-Avoid ≤\_\{FP\^{}NP\} Avoid}} \label{sec:positive}

We now prove the main positive result: the generalized range avoidance problem (with $\kappa=O(\log n)$) $\FP^\NP$-reduces to $\Avoid$. This implies that $\CollisionAvoid\le_{\FP^\NP}\Avoid$ by Fact \ref{fact: basic facts}~(\ref{fact: collision reduces to multicollision}).

\begin{restatable}{theorem}{thmmain}\label{thm: main}
    Let $\kappa=\kappa(n)\ge 1$ with $\kappa(n)=O(\log n)$. There are deterministic polynomial-time algorithms $f,g$ such that given any instance $C:\zo^n\to\zo^{n-\kappa+1}$ of $\kAvoid{\kappa}$:
    \begin{compactitem}
    \item $f(C)$ outputs a circuit that stretches at least one bit.
    \item Let $y\notin\Range(f(C))$. Then $g(C,y)$ outputs a list of strings $y_1,\dots,y_\ell\in\zo^{n-\kappa+1}$ such that at least one of them is a solution to the $\kAvoid{\kappa}$ instance $C$.
    \end{compactitem}
    Subsequently, $\kAvoid{\kappa}\le_{\FP^\NP}\Avoid$.
\end{restatable}

\begin{corollary}
    For any $\kappa,\eta=O(\log n)$, $\kAvoid{\kappa}\le_{\FP^\NP}\kAvoid{\eta}$.
\end{corollary}

\begin{proof}
    $\kAvoid{\kappa}\le_{\FP^\NP}\Avoid$ by Theorem \ref{thm: main}, and $\Avoid\equiv \kAvoid{0}\le_{\FP}\kAvoid{\eta}$.
\end{proof}

We give two different proofs of \Cref{thm: main} that follows from essentially the same construction. The first one is a direct self-contained proof based on a pairwise independent hash function. The second proof is more structural and exploits the notion of zero-error dispersers for $t$ independent sources. We present both proofs as we believe that the second proof is insightful, and the notion and construction of $t$-source zero-error dispersers might be of independent interest.

\subsection{A Direct Proof via Pairwise Independence} \label{sec:positive:direct}

\thmmain*

\begin{proof}
Let $b,q,m$ be parameters, and let $\cH_\sigma(\cdot):\zo^{bn}\to\zo^m$ be a family of pairwise independent hash functions with seed length $bn+2m$ (see Lemma \ref{prop: pairwise independence}). The reduction works as follows. Given a circuit $C$, construct:
\[
    E_C\;:\; \sigma,\{x_{i,j}\}_{1\le i\le q,1\le j\le b} \; \mapsto\;  C^{\otimes bq}(\{x_{i,j}\}_{1\le i\le q,1\le j\le b}),h_1,\dots,h_q,
\]
where $h_i := \cH_\sigma(x_{i,1}\circ\dots\circ x_{i,b})$, and $C^{\otimes bq}$ denotes the direct product of $C$ for $bq$ copies. That is, we construct a circuit $E_C$ by creating $bq$ copies of $C$, viewed as $q$ groups of $b$ copies, and append a hash value of the input to each group; the hash seed $\sigma$ is given as another input to $E_C$. 

We set the parameters such that the circuit $E_C$ stretches at least one bit. The input length of $E_C$ is $|\sigma|+bqn$ and its output length is $bq(n-\kappa+1)+qm$, so its stretch is
\[
    \bigl(bq(n-\kappa+1)+qm\bigr)-\bigl(|\sigma|+bqn\bigr)\;=\; q\bigl(m-b(\kappa-1)\bigr)-(bn+2m).
\]
Let $t\ge 1$ be a parameter to be determined later. We set
\[
    q := 2(n+2\kappa),\qquad b := 2t,\qquad m := \kappa b-t\ge 1.
\]
Note that $m-b(\kappa-1)=b-t=t$, so $q\bigl(m-b(\kappa-1)\bigr)=2t(n+2\kappa)=b(n+2\kappa)$. Hence the stretch is at least $b(n+2\kappa)-(bn+2m)=2t>0$. 

We claim that for every $\{y_{i,j}\},v_1,\dots,v_q$ that is not in the range of $E_C$, there exists $1\le i\le q$ and $1\le j\le b$ such that $|C^{-1}(y_{i,j})| < 2^\kappa$; subsequently, we can define $f(C) := E_C$, and 
\[ 
g(C,\{y_{i,j}\},v_1,\dots,v_q) := \{y_{i,j}\}.
\]
The reduction $\kAvoid{\kappa}\le_{\FP^\NP}\Avoid$ is then straightforward, as $2^\kappa=\poly(n)$ and the property $|C^{-1}(y)|\ge 2^\kappa$ can be witnessed by an $\NP$ query.

Towards a contradiction, assume that $|C^{-1}(y_{i,j})|\ge 2^\kappa$ for all $i\le q,j\le b$. Let $S_{i}=C^{-1}(y_{i,1})\times \dots\times C^{-1}(y_{i,b})$ be the set of pre-images of the $i$-th block for group $i$, so $|S_i|=\prod_{j=1}^b|C^{-1}(y_{i,j})|\ge 2^{\kappa b}$. We show that over a random seed  $\sigma$ of the hash function, $v_i\notin\cH_\sigma(S_i)$ with small probability. 

\begin{proposition}
$\Pr_\sigma[v_i\notin\cH_\sigma(S_i)] \le \frac{2^m}{|S_i|}\le \frac{2^m}{2^{\kappa b}} = 2^{-t}$.
\end{proposition}

\begin{proof}
We prove the first inequality via a standard second-moment argument; the other inequalities are straightforward calculations. Let $Z_s$ be the random variable $\Id[\cH_\sigma(s)=v_i]$ for $s\in S_i$, and $Z=\sum_{s\in S_i} Z_s$.

By linearity of expectation, we have $\mathbb{E}[Z]=|S_i|/2^m$. By pairwise independence of $\cH$, we have $\Var(Z)\le\sum_{s\in S_i}\Var(Z_s)\le \sum_{s\in S_i}\Ex[Z_s]\le \Ex[Z]$. Then by Chebyshev's inequality, we have
\[
\Pr[v_i\notin\cH_\sigma(S_i)]=\Pr[Z=0]\le\Pr[|Z-\Ex[Z]|\ge \Ex[Z]]\le\frac{\mathrm{Var}(Z)}{\mathbb{E}[Z]^2}\le \frac{1}{\mathbb{E}[Z]}=\frac{2^m}{|S_i|}.\qedhere
\]
\end{proof}

Let $t=\lceil \log_2 q \rceil + 2$, so $2^{-t}\le 1/(2q)$. By the union bound over all groups, we can see that
\[
\Pr_{\sigma}[\exists 1\le i\le q~v_i\notin\cH_{\sigma}(S_i)] \le q\cdot \frac{1}{2q}=\frac{1}{2} < 1.
\]
As a result, there exists a seed $\sigma$ such that for every $1\le i\le q$, $v_i\in\cH_\sigma(S_i)$. By the definition of $E_C$, this implies that $\{y_{i,j}\}_{i,j},v_1,\dots,v_q$ is in the range of $E_C$, leading to a contradiction.
\end{proof}

\subsection{A Proof via \texorpdfstring{$t$}{t}-Source Zero-Error Dispersers}
\label{sec: proof via disperser}

We will prove Theorem \ref{thm: main} using an explicit construction of $t$-source zero-error dispersers with almost optimal rate. Recall that the rate of a $t$-source zero-error $k$-disperser $D: (\zo^n)^t \to \zo^m$ is defined by $\rho = m/(tk)$. We begin by stating the disperser construction.

\begin{theorem} \label{thm:t-source-disperser} 
    Let $c_{\Cohen}$ be the constant in Lemma \ref{lem:two-source-disperser}, and let $c_0 := \max\{c_{\Cohen}, 1\}$. There is a constant $c\ge 1$ such that the following holds. For all sufficiently large $n$, integer $1 \le k \le n$, and target rate $0 < \rho < 1$, let $r = 1/(1-\rho)$, there are integers $t$ and $m$ satisfying
    \begin{align*}
        t \le c \cdot \left(r + \frac{r^2(\log(nr))^{c_0}}{k} \right),
        \qquad 
        1 \ge \frac{m}{tk} \ge \rho,
    \end{align*}
    such that there is an explicit $t$-source zero-error $k$-disperser $D_{n,k,\rho}: (\zo^n)^t \to \zo^m$.
\end{theorem}

We first derive Theorem \ref{thm: main} from this construction. Its proof is deferred to Section \ref{sec:construction-t-source-disperser}.

\thmmain*

\begin{proof}
For sufficiently large $n$, apply \Cref{thm:t-source-disperser} with $k := \kappa$ and $\rho:=1-1/(2\kappa)$. Since $\kappa=O(\log n)$, the resulting $t,m\in\polylog(n)$, and
\begin{equation*}
    m\ge\left(1-\frac1{2\kappa}\right)t\kappa>t(\kappa-1).
\end{equation*}
Let $m' := t(\kappa-1)+1 \le m$ and $D: (\zo^n)^t \to \zo^{m'}$ be $D_{n,k,\rho}$ with the first $m'$ output bits. By definition, $D$ is also a $t$-source zero-error $k$-disperser.

Given an instance $C: \zo^n \to \zo^{n-\kappa+1}$ of $\kAvoid{\kappa}$, we define the circuit $C': (\zo^n)^t \to \zo^{nt+1}$ as
\begin{equation*}
    C'(x_1, \dots, x_t) := (C(x_1), \dots, C(x_t), D(x_1, \dots, x_t)).
\end{equation*}
We claim that for any $(y_1, \dots, y_t, z) \in (\zo^{n-\kappa+1})^t \times \zo^{m'}$ not in the range of $C'$, there exists some $1\le i\le t$ such that $|C^{-1}(y_i)| < 2^{\kappa}$. Suppose, towards the contradiction, that $|C^{-1}(y_i)| \ge 2^{\kappa}$ for all $1\le i\le t$, then the sets $S_i := C^{-1}(y_i)$ meets the entropy threshold of $D$. By definition, $D(S_1, \dots, S_t) = \zo^{m'}$. This puts $(y_1, \dots, y_t, z)$ in the range of $C'$, a contradiction.

The theorem follows by defining $f(C):=C'$ and $g(C,y_1,\dots,y_t,z):=(y_1,\dots,y_t)$. Since $\kappa = O(\log n)$, one may find this $y_i$ with at most $t$ queries to the $\NP$ oracle. This completes the proof. 
\end{proof}

\subsubsection{Construction of High-Rate \texorpdfstring{$t$}{t}-Source
Zero-Error Dispersers}
\label{sec:construction-t-source-disperser}

It remains to prove Theorem \ref{thm:t-source-disperser}. The construction is based on two simple observations on disperser with multiple sources; both are standard tricks in literature of dispersers and extractors (see \cite{DBLP:journals/rsa/GabizonS12} and references therein). The first one shows how to reduce the seed length of a seed-wise seed $t$-source zero-error disperser with a cost on the error parameter, by applying a direct product on the disperser with the same seed. The proof is a simple union bound.

\begin{proposition} \label{prop:direct-product}
    Let $D: \zo^d \times (\zo^n)^t \to \zo^m$ be a seed-wise seeded $t$-source zero-error $(k,\eps)$-disperser. For any integer $b \ge 1$, the function $D': \zo^d \times (\zo^n)^{bt} \to \zo^{bm}$ defined by
    \begin{equation*}
        D'(s, x_1, \dots, x_{bt}) := \left( D(s, x_1, \dots, x_t), D(s, x_{t+1}, \dots, x_{2t}), \dots, D(s, x_{(b-1)t+1}, \dots, x_{bt}) \right)
    \end{equation*}
    is a seed-wise seeded $bt$-source zero-error $(k, b\eps)$-disperser.
\end{proposition}

The second observation is that we can construct a (seedless) $t$-source zero-error disperser with good rate by composing a seeded one with good rate and a seedless one with sub-optimal rate. Specifically, we run the seedless zero-error disperser on $t'$ sources (typically, $t' \ll t$), treating the output as a seed, and apply the seeded zero-error disperser on the rest of the sources.

\begin{proposition} \label{prop:seed-removal}
    Let $D_1: (\zo^n)^t \to \zo^d$ be a $t$-source zero-error $k$-disperser, and let $D_2: \zo^d \times (\zo^n)^{t'} \to \zo^m$ be a seeded $t'$-source zero-error $k'$-disperser. Then the function $D': (\zo^n)^{t+t'} \to \zo^m$ defined by
    \begin{equation*}
        D'(x_1, \dots, x_{t+t'}) := D_2 \left( D_1(x_1, \dots, x_t), x_{t+1}, \dots, x_{t+t'} \right)
    \end{equation*}
    is a $(t+t')$-source zero-error $\max\{k,k'\}$-disperser.
\end{proposition}

\begin{proof}[Proof of \Cref{thm:t-source-disperser}]
    Assume that $\rho \ge 1/2$; this is without loss of generality, as when $\rho$ is smaller, one can always apply the construction with $\rho = 1/2$. Therefore $r \ge 2$.
    
    Let $c_1, c_2$ be the constant from Lemma \ref{lem:seeded-disperser} with $c = 1$, and let $\gamma$ be the constant from Lemma \ref{lem:two-source-disperser}. Let $c_3$ be an integer such that $c_3 \ge \max \{1, 2c_2/\gamma\}$. Set
    \begin{align*}
        p := \left\lceil \frac{4r(\log(nr))^{c_0}}{k} \right\rceil, && \ell := \left\lceil \left( 1 - \frac{1}{2r} \right) pk \right\rceil.
    \end{align*}
    
    In the first step, we apply Lemma \ref{lem:seeded-disperser} to get a seeded zero-error disperser for the concatenation of $p$ blocks. Let $D_1: \zo^d \times (\zo^n)^p \to \zo^\ell$ be the function defined by
    \begin{equation*}
        D_1(s, x_1, \dots, x_p) := D^{\MRZ}_{pn,\ell,pk}(s, x_1 \circ \dots \circ x_p).
    \end{equation*}
    For sufficiently large $n$, we have that 
    \begin{align*}
        \log \ell + c_1 & \le \log (pk) + c_1 \\
        & \le 3 + \log r + c_0 \log \log (nr) + \log k + c_1 \tag*{(Since $p \le 8r(\log(nr))^{c_0}$)} \\
        & \le 2 \log (nr) - 1 \tag*{(For sufficiently large $n$)} \\
        & \le 2 (\log (nr))^{c_0} - 1 \tag*{($c_0 \ge 1$)} \\
        & \le \left\lfloor \frac{pk}{2r} \right\rfloor. \tag*{(By definition of $p$)}
    \end{align*}
    Thus, $pk \ge \ell + \log \ell + c_1$. By Lemma \ref{lem:seeded-disperser} with $c := 1$, $D^{\MRZ}_{pn,\ell,pk}$ is a seed-wise seeded zero-error $(pk, 2^{-\ell})$-disperser. Hence, $D_1$ is a seed-wise $p$-source zero-error $(k, 2^{-\ell})$-disperser. For large $n$, the seed length $d$ is bounded by
    \begin{equation} \label{eq:proof-disperser:d-bound}
        d \le c_2 (\ell + \log(pn)) \le 2c_2pk.
    \end{equation}
    
    We then apply Proposition \ref{prop:direct-product} to increase the domain $D_1$ without blowing up the seed length. Let $b := \lceil 4 c_3 r \rceil \le 8 c_3 r$. By Proposition \ref{prop:direct-product}, the function $D_2: \zo^d \times (\zo^n)^{bp} \to \zo^{b\ell}$ defined by
    \begin{equation*}
        D_2(s, x_1, \dots, x_{bp}) = D_1(s, x_1, \dots, x_p), \dots, D_1(s, x_{(b-1)p+1}, \dots, x_{bp})
    \end{equation*}
    is a seed-wise seeded $(bp)$-source zero-error $(k, b2^{-\ell})$-disperser. Since $r \ge 2$, for sufficiently large $n$,
    \begin{equation*}
        \ell \ge \frac{3}{4} pk \ge 3r(\log(nr))^{c_0} \ge \log c_3 + \log r + 3 \ge \log b.
    \end{equation*}
    Thus, $b2^{-\ell} < 1$, which means that $D_2$ is a seeded $bp$-source zero-error $k$-disperser.
    
    We now instantiate Corollary \ref{cor:t-source-disperser-cohen} to get a seedless zero-error disperser with sub-optimal rate. Let $q := c_3 p$. Since $p \le 8r(\log(nr))^{c_0}$, for sufficiently large $n$,
    \begin{equation*}
        (\log (qn))^{c_0} \le (3 + \log c_3 + \log(nr) + c_0 \log \log nr)^{c_0} \le 2(\log(nr))^{c_0}.
    \end{equation*}
    On the other hand,
    \begin{equation*}
        qk \ge 4c_3r(\log(nr))^{c_0} \ge 2(\log(nr))^{c_0}.
    \end{equation*}
    Thus, $(\log (qn))^{c_0} \le qk$. By Corollary \ref{cor:t-source-disperser-cohen}, $D^{\Cohen}_{n,k,2q}$ is an explicit $2q$-source zero-error $k$-disperser.
    
    Let $D_3: (\zo^n)^{2q} \to \zo^d$ be the first $d$ output bits of $D^{\Cohen}_{n,k,2q}$. $D_3$ is also a $2q$-source zero-error $k$-disperser. Note that the truncation is possible since
    \begin{equation*}
        \gamma qk = \gamma c_3 pk \ge 2c_2 pk \ge d,
    \end{equation*}
    where the second inequality is by the definition of $c_3$, and the last equality is by Equation \eqref{eq:proof-disperser:d-bound}.
    
    Finally, applying Proposition \ref{prop:seed-removal} to $D_3$ and $D_2$ gives a single function $D: (\zo^n)^t \to \zo^m$ with $t := bp + 2q$ and $m := b\ell$ that is an explicit $t$-source zero-error $k$-disperser. Note that
    \begin{align*}
        t & \le (4c_3 r + 1 + 2c_3)p \\
        & \le 7c_3 r \left\lceil \frac{4r(\log(nr))^{c_0}}{k} \right\rceil \\
        & \le 28c_3 \left( r + \frac{r^2(\log(nr))^{c_0}}{k} \right)
    \end{align*}
    and
    \begin{align*}
        \frac{m}{tk} = \frac{\ell}{pk} \cdot \frac{b}{b+2c_3} \ge \left(1-\frac{1}{2r}\right)^2 \ge \rho,
    \end{align*}
    where the second inequality follows from the definition of $\ell$ and $b$. This completes the proof.
\end{proof}

\newcommand{\LHL}{\mathsf{LHL}}

\begin{remark}[Connections with Section \ref{sec:positive:direct}]
    Recall that the leftover hash lemma (see \cite[Theorem 6.18]{Vadhan12}) shows that pairwise-independent hash gives a seeded extractor, which does not necessarily give \emph{seed-wise} zero-error disperser. Section \ref{sec:positive:direct} instead proved a slightly weaker guarantee: the function $D^{\LHL}: \zo^d \times \zo^n \to \zo^m$ satisfies that, for every $S \subseteq \zo^n$ with $|S| \ge 2^k$, and every $z\in \zo^m$,
    \begin{equation*}
        \Pr_{s \gets \zo^d}[z \in D_s(S)] \ge 1 - \eps,
    \end{equation*}
    for carefully chosen $d, k, \eps$. As long as $\eps < 1$, this still implies that $D$ is a seeded zero-error disperser. It can be verified that the direct product construction in Proposition \ref{prop:direct-product} works also for this weaker definition. Section \ref{sec:positive:direct} can be viewed as constructing a seeded $t$-source zero-error disperser in this way. It then directly prove the reduction by observing that one can put the seed in the input of the $\Avoid$ circuit, rather than building a seedless disperser. 
\end{remark}

\newcommand{\GS}{\mathsf{GS}}

\begin{remark}[Comparison with \cite{DBLP:journals/rsa/GabizonS12}] \label{rem:comparison-GS}
    \citet[Theorem~5.14]{DBLP:journals/rsa/GabizonS12} construct an explicit $t$-source zero-error $k$-disperser for $k \ge (\log n)^{c_\GS}$, $t = O(\log n/\log k)$ and $m = \lceil \eta k \rceil$ for some constants $c_\GS > 0$ and $\eta \in (0, 1)$. Their construction is in fact \emph{strongly hitting}: for any sets $S_1, S_2, \dots, S_t$ each of size at least $2^k$, over the uniformly random distribution over $S_1 \times \dots \times S_t$, each output occurs with probability at least $2^{-(m+3)}$.

    In contrast, \Cref{thm:t-source-disperser} applies to every integer $1\le k\le n$ and achieves arbitrary rate $\rho < 1$. When $\rho$ is a constant, our $t$-source zero-error $k$-disperser needs $O(1+(\log n)^{c_0}/k)$ number of sources. Our construction has much better rate and requires less sources when $k \le (\log n)^{c_\GS}$ or $(\log n)^{c_0} \le k \le n^{o(1)}$. However, our construction is not strongly hitting.
\end{remark}

\section{Consequences for Reducibility to \texorpdfstring{$\Avoid$}{Avoid}}

As a warm-up, we show a special case of a more general result, namely promise problems that are single-query reducible to $\Avoid$ are tractable.

\begin{theorem}\label{thm: one query BPP}
    Any promise problem that is $1$-query reducible to $\Avoid$ is in $\prBPP$.
\end{theorem}

\begin{figure}
    \centering
    \definecolor{figbad}{RGB}{213,94,0}
    \definecolor{figgood}{RGB}{0,114,178}
    \definecolor{figout}{RGB}{0,158,115}
    \tikzset{
        bad first/.style={fill=figbad!28},
        bad extra/.style={preaction={fill=figbad!8}, pattern={Lines[angle=45, distance=2.6pt, line width=0.5pt]}, pattern color=figbad!90!black},
        good first/.style={fill=figgood!22},
        good extra/.style={preaction={fill=figgood!8}, pattern={Lines[angle=45, distance=2.6pt, line width=0.5pt]}, pattern color=figgood!90!black},
        out gap/.style={fill=figout!50},
        out half/.style={fill=figout!15},
    }
    \newcommand{\swatch}[1]{\tikz[baseline=-0.55ex]{\path[#1] (0,-0.95ex) rectangle (1.35em,0.95ex); \draw[black!50, line width=0.3pt] (0,-0.95ex) rectangle (1.35em,0.95ex);}}
    \begin{tikzpicture}[x=0.38cm, y=0.5cm, font=\small, >=stealth]
        \fill[bad first] (0,0) rectangle (4,1);
        \fill[bad extra] (0,1) rectangle (1,4);
        \fill[bad extra] (1,1) rectangle (2,2);
        \fill[good first] (4,0) rectangle (9,1);
        \fill[good extra] (4,1) rectangle (5,3);
        \fill[good extra] (5,1) rectangle (6,2);
        \fill[out gap] (9,0) rectangle (16,1);
        \fill[out half] (16,0) rectangle (32,1);
        \foreach \i/\h in {0/4,1/2,2/1,3/1,4/3,5/2,6/1,7/1,8/1,9/1,10/1,11/1,12/1,13/1,14/1,15/1,16/1,17/1,18/1,19/1,20/1,21/1,22/1,23/1,24/1,25/1,26/1,27/1,28/1,29/1,30/1,31/1} {
            \foreach \j in {1,...,\h} {\draw[white, line width=0.4pt] (\i,\j-1) rectangle (\i+1,\j);}
        }
        \draw[black!60, dashed] (0,1) -- (32,1);
        \draw[black!60] (32,0) -- (32,1);
        \draw[line width=1.8pt, line join=round] (0,4) -- (1,4) -- (1,2) -- (2,2) -- (2,1) -- (4,1) -- (4,3) -- (5,3) -- (5,2) -- (6,2) -- (6,1) -- (9,1) -- (9,0) -- (32,0);
        \draw[->] (-0.6,0) -- (33.4,0) node[right] {$w\in\zo^{m+1}$};
        \draw[->] (0,-0.6) -- (0,5.2);
        \node[rotate=90, anchor=south] at (-1.3,2.4) {$|D_x^{-1}(w)|$};
        \foreach \y in {1,2,3,4} {\draw (-0.2,\y) -- (0,\y); \node[left, font=\scriptsize, inner sep=1.5pt] at (-0.2,\y) {$\y$};}
        \foreach \xx/\lab in {9/{|\Range(D_x)|}, 16/{2^m}, 32/{2^{m+1}}} {\draw (\xx,0) -- (\xx,-0.3); \node[below, font=\scriptsize, inner sep=1.5pt] at (\xx,-0.3) {$\lab$};}
        \draw[decorate, decoration={brace, amplitude=3pt, raise=1pt}] (0,4) -- (4,4) node[midway, above=4pt, font=\scriptsize] {bad};
        \draw[decorate, decoration={brace, amplitude=3pt, raise=1pt}] (4,3) -- (9,3) node[midway, above=4pt, font=\scriptsize] {good};
        \draw[decorate, decoration={brace, amplitude=3pt, raise=1pt}] (9,1) -- (32,1) node[midway, above=4pt, font=\scriptsize] {$w\notin\Range(D_x)$, hence good};
    \end{tikzpicture}

    \smallskip
    {\small
    By definition: $\swatch{bad extra}+\swatch{good extra}=\swatch{out gap}$; also $\swatch{out half}=2^m$.

    \smallskip
    \setlength{\tabcolsep}{9pt}%
    \begin{tabular}{@{}lccr@{\ }l@{}}
        \toprule
        & $2^{m+1}p_x$ & $2^m q_x$ & \multicolumn{2}{c}{$2^m(2p_x-q_x)$} \\
        \cmidrule(lr){2-2}\cmidrule(lr){3-3}\cmidrule(lr){4-5}
        $x\in\Pi_\YES$ (accept $=$ good) & $\swatch{good first}+\swatch{out gap}+\swatch{out half}$ & $\swatch{good first}+\swatch{good extra}$ & $\swatch{out half}+\bigl(\swatch{out gap}-\swatch{good extra}\bigr) = 2^m+\swatch{bad extra}$ & $\ge 2^m$ \\
        $x\in\Pi_\NO$ (accept $=$ bad) & $\swatch{bad first}$ & $\swatch{bad first}+\swatch{bad extra}$ & $-\swatch{bad extra}$ & $\le 0$ \\
        \bottomrule
    \end{tabular}
    }
    \caption{Proof of \Cref{thm: one query BPP} for $\ell=m+1$. Columns are the strings $w\in\zo^{m+1}$, and the bold line denotes the number of preimages $|D_x^{-1}(w)|$. A string is \emph{good} if $S(x,w)$ answers correctly; strings outside $\Range(D_x)$ are good as assumed by the reduction, other strings can be good or bad.}
    \label{fig:one-query}
\end{figure}

\begin{proof}
Let $(R,S)$ be a $1$-query reduction from a promise problem $\Pi=(\Pi_\YES,\Pi_\NO)$ to $\Avoid$. Fix an input $x\in\Pi_\YES\cup\Pi_\NO$, and let $D_x:=R(x)$ with $D_x:\zo^{m}\to\zo^{\ell}$ and $\ell\ge m+1$. Define $\tau_x:\zo^{\ell}\to\zo$ by $\tau_x(w):=1$ if $S(x,w)$ decides that $x\in\Pi_\YES$, and $\tau_x(w):=0$ otherwise, and let
\[ p_x:=\Pr_{w\gets\zo^{\ell}}[\tau_x(w)=1], \qquad q_x:=\Pr_{z\gets\zo^{m}}[\tau_x(D_x(z))=1]. \]
\Cref{fig:one-query} illustrates the counting arguments in the following two claims.

\begin{claim}\label{claim: promise yes}
For every $x\in\Pi_\YES$, $2p_x-q_x\ge 1$.
\end{claim}
\begin{proof}
For every $w\notin\Range(D_x)$, the string $w$ is a valid answer to the query, so $S(x,w)$ correctly decides that $x\in\Pi_\YES$, i.e., $\tau_x(w)=1$. Subsequently, the set $W:=\{w:\tau_x(w)=0\}$ of strings on which $\tau_x$ evaluates to $0$ is a subset of $\Range(D_x)$. By the definition of $p_x$, we have $|W|=(1-p_x)\cdot 2^\ell$. Moreover, as distinct elements $w_1,w_2\in W\subseteq\Range(D_x)$ must have disjoint non-empty sets of preimages under $D_x$, at least $|W|$ seeds $z\in\zo^{m}$ satisfy $\tau_x(D_x(z))=0$. Therefore
\[ 1-q_x\;\ge\; \frac{|W|}{2^m} \; \ge \;\frac{(1-p_x)\cdot 2^{\ell}}{2^{m}}\;\ge\; 2(1-p_x), \]
i.e., $2p_x-q_x\ge 1$.
\end{proof}

\begin{claim}\label{claim: promise no}
For every $x\in\Pi_\NO$, $2p_x-q_x\le 0$.
\end{claim}
\begin{proof}
In this case, for every $w\notin\Range(D_x)$, $S(x,w)$ correctly decides that $x\notin\Pi_\YES$, so $\tau_x(w)=0$, i.e., $\{w:\tau_x(w)=1\}\subseteq\Range(D_x)$. By the same counting as in \Cref{claim: promise yes}, at least $p_x\cdot 2^{\ell}$ seeds $z$ satisfy $\tau_x(D_x(z))=1$. Subsequently $q_x\ge p_x\cdot 2^{\ell}/2^{m}\ge 2p_x$, i.e., $2p_x-q_x\le 0$.
\end{proof}

The probabilistic polynomial-time algorithm works as follows. Given $x\in\zo^n$, it estimates $p_x$ and $q_x$ up to additive error $1/8$ with failure probability $1/6$ each (by empirical estimation over $O(1)$ random samples), and accepts if and only if the estimate of $2p_x-q_x$ is at least $1/2$. Since the estimate of $2p_x-q_x$ has error at most $3/8<1/2$, by the two claims above, we can conclude $\Pi\in\prBPP$. \Cref{fig:one-query} provides a proof by picture. 
\end{proof}

We now generalize \Cref{thm: one query BPP} to multiple adaptive queries to $\kAvoid{\kappa}$ (recall that $\Avoid\equiv\kAvoid{0}$) following essentially the same strategy. Intuitively, for a reduction that makes $k$ adaptive queries, we will design a randomized algorithm as follows: it takes a transcript $h$ of the first $t$ queries, lets $D$ be the next query, samples a string $w$, and recursively calls itself on the transcript $\langle h,(D,w)\rangle$ (with fresh randomness). The algorithm satisfies the invariant that if $h$ is a valid partial transcript, i.e., all answers to $\Avoid$-queries are correct, it will decide the promise problem correctly with $2/3$ probability; it then suffices to call the algorithm with an empty transcript. 

\begin{theorem}\label{thm: adaptive-k}
Let $\kappa = \kappa(n) \ge 0$ and $k=k(n)\ge 1$. Any promise problem that is $k$-query adaptively reducible to $\kAvoid{\kappa}$ is in $\prBPTIME[2^{O(k)}\cdot n^{O(1)}]$. 
\end{theorem}

\begin{proof}
    Fix the promise problem $\Pi=(\Pi_\YES,\Pi_\NO)$ and the reduction $\cR$ that makes $k$ distinct adaptive queries. We assume, without loss of generality, that $\cR$ makes exactly $k$ queries. Let $x\in\zo^n$ be an input in the promise. A transcript of $\cR(x)$ for the first $t$ queries is a list $(D_1,w_1),\dots,(D_t,w_t)$, where the reduction queries $D_1$, and given the answer $w_1$, it queries $D_2$, etc. A transcript is said to be \emph{valid} if for every $1\le i\le t$, where $D_i:\zo^{m_i}\to\zo^{\ell_i}$, we have $w_i\in\zo^{\ell_i}\setminus\Range_{\ge 2^{\kappa}}(D_i)$, where $\Range_{\ge 2^{\kappa}}(D_i)$ is defined as the set of strings $w$ such that $|D_i^{-1}(w)|\ge 2^{\kappa}$.

    Let $\eps\in(0,1)$ be a parameter to be determined. We will design a randomized algorithm $A_{\cR}(x,h)$ with the invariant that, given $x$ in the promise and a transcript $h$ of $\cR(x)$ for $t$ queries, if $h$ is a valid transcript, then it decides whether $x\in\Pi_\YES$ with error at most $\eps$. The algorithm is designed recursively. In the boundary case $t=k$, the reduction has made all queries, and $A_{\cR}$ will output the output of the reduction $\cR$ following the transcript $h$. By the correctness of the reduction, if $h$ is a valid transcript, it decides whether $x\in\Pi_\YES$ with no error. In the rest of the proof, we consider the recursion case. 

    Let $h$ be a transcript of the first $t-1$ queries, and assume that it is a valid transcript. Suppose that the next query made by $\cR(x)$ given the answers in $h$ is $D_{t}:\zo^{m_t}\to\zo^{\ell_t}$ with $\ell_t>m_t -\kappa$. We define $s_t := \ell_t - m_t +\kappa$ and
    \begin{align*}
    p_h &:= \Ex_{w\gets\zo^{\ell_t}}\left[\tau(w)\right],  &&
    q_h := \Ex_{z\gets\zo^{m_t}}\left[\tau(D_t(z))\right],
    \end{align*} 
    where $\tau(w) := A_\cR(x,\langle h,(D_t,w)\rangle)\in\zo$ is a randomized algorithm, and the expectations are defined over the randomness of $w$ (or $z$) as well as an independent random seed of the algorithm $\tau(\cdot)$. 
        
    Let $\rho(w):=|D_t^{-1}(w)|$. By the definitions, we can observe that
    \begin{align*}
        q_h = \frac{1}{2^{m_t}}\sum_{z\in\zo^{m_t}} \Ex[\tau(D_t(z))] = \frac{1}{2^{m_t}}\sum_{w\in\zo^{\ell_t}}\rho(w)\cdot\Ex[\tau(w)] = 2^{s_t}\Ex_{w\gets\zo^{\ell_t}}[2^{-\kappa} \cdot \tau(w)\cdot\rho(w)].
    \end{align*} 
    Subsequently, we have 
    \[
        p_h - 2^{-s_t}\cdot q_h = \Ex_{w\gets\zo^{\ell_t}}[\tau(w)(1 - 2^{-\kappa} \cdot \rho(w))]. 
    \]
        
    Suppose that $x\in\Pi_\YES$. We will calculate the expectation above using the total expectation formula, conditioned on whether $w\in\Range_{\ge 2^{\kappa}}(D_t)$. For $w\notin\Range_{\ge 2^{\kappa}}(D_t)$, we know that $\langle h,(D_t,w)\rangle$ is a valid transcript, and thus $\Ex[\tau(w)]\ge 1-\eps$ by the invariant of the algorithm. Note that
    \begin{equation}
        \Ex_{w \gets \zo^{\ell_t}} \left[ 1 - 2^{-\kappa} \cdot \rho(w) \right] = 1 - 2^{-s_t}.\label{equ: prob rho inverse}
    \end{equation}
    Let $r := \Ex_{w \gets \zo^{\ell_t}} \left[ \left( 1 - 2^{-\kappa} \cdot \rho(w) \right) \Id[w\in\Range_{\ge 2^{\kappa}}(D_t)] \right]$. Then we have 
    \begin{align}
        & \Ex_{w\gets\zo^{\ell_t}}[\tau(w)(1 - 2^{-\kappa} \cdot \rho(w))]\nonumber \\ 
        =  & \Ex_{w\gets\zo^{\ell_t}}[\tau(w)(1 - 2^{-\kappa} \cdot \rho(w)) \Id[w\notin\Range_{\ge 2^{\kappa}}(D_t)]] \nonumber\\
        & \qquad\qquad + \Ex_{w\gets\zo^{\ell_t}}[\tau(w)(1 - 2^{-\kappa} \cdot \rho(w)) \Id[w\in\Range_{\ge 2^{\kappa}}(D_t)]] \nonumber\\ 
        \ge & (1-\eps)\Ex_{w\gets\zo^{\ell_t}}[(1 - 2^{-\kappa} \cdot \rho(w)) \Id[w\notin\Range_{\ge 2^{\kappa}}(D_t)]]\nonumber \\
        &\qquad\qquad + \Ex_{w\gets\zo^{\ell_t}}[(1 - 2^{-\kappa} \cdot \rho(w)) \Id[w\in\Range_{\ge 2^{\kappa}}(D_t)]] \nonumber\\ 
        = & (1 - 2^{-s_t} - r) (1 - \eps) + r \tag{\Cref{equ: prob rho inverse} and the definition of $r$}\\ 
        = & (1 - 2^{-s_t}) - \eps(1 - 2^{-s_t} - r) \ge \frac{1}{2} - \eps, \label{equ: yes case prob k}
    \end{align}
    where the third line follows from the facts that $1 - 2^{-\kappa}\cdot\rho(w)>0$ iff $w\notin\Range_{\ge 2^{\kappa}}(D_t)$, that $\tau(w)\in[0,1]$ for any $w$, and that $\Ex[\tau(w)]\ge 1-\eps$ for every $w\notin\Range_{\ge 2^{\kappa}}(D_t)$; the last inequality follows from the fact that $-r \le \Ex_{w \gets \zo^{\ell_t}} \left[ 2^{-\kappa} \cdot \rho(w) \right] = 2^{-s_t}$. 
    
    Similarly, for $x\in\Pi_\NO$,
    \begin{align}
        & \Ex_{w\gets\zo^{\ell_t}}[\tau(w)(1 - 2^{-\kappa} \cdot \rho(w))] \nonumber \\
        = & \Ex_{w\gets\zo^{\ell_t}}[\tau(w)(1-2^{-\kappa}\cdot\rho(w)) \Id[w\notin\Range_{\ge 2^{\kappa}}(D_t)]] \nonumber\\ 
         & \qquad\qquad + \Ex_{w\gets\zo^{\ell_t}}[\tau(w)(1-2^{-\kappa}\cdot\rho(w)) \Id[w\in\Range_{\ge 2^{\kappa}}(D_t)]] \nonumber\\
        \le & (1 - 2^{-s_t} - r) \eps + 0 \le \eps, \label{equ: no case prob k}
    \end{align}
    where the last inequality follows from $-r\le 2^{-s_t}$. We can then set $\eps = 1/10$ and define $A_{\cR}(x,h)$ as the following algorithm: it estimates $p_h$ and $q_h$ up to additive error $1/20$ with failure probability $1/20$ each by empirical estimation over $O(1)$ samples, each of which will run $A_{\cR}$ recursively (on fresh independent random seeds), and accepts if and only if the estimate of $p_h - 2^{-s_t}\cdot q_h$ is at least $1/4$. The correctness of $A_\cR$ (defined by the invariant) follows from \eqref{equ: yes case prob k} and \eqref{equ: no case prob k}. 

    Now we analyze the running time of the algorithm $A_\cR$. Given a transcript of the first $t$ queries, the algorithm makes $O(1)$ recursive calls on transcripts of $t+1$ queries, and runs in $\poly(n)$ time to simulate the reduction. Therefore the running time is determined by the recurrence $T(k,n) = O(T(k-1,n)) + n^{O(1)}$, which satisfies $T(k,n)=2^{O(k)}\cdot n^{O(1)}$. The theorem follows by running $A_\cR(x,\langle\rangle)$ on the empty transcript, which is trivially valid, so that $A_\cR$ decides whether $x\in\Pi_\YES$ with error at most $\eps = 1/10 < 1/3$. This completes the proof. 
\end{proof}

\begin{remark}[Generalization to Randomized Reduction]\label{rem: randomized reduction robust}
    An interesting question is whether \Cref{thm: adaptive-k} can be generalized to $\prBPP^{\kAvoid{\kappa}[k]}\subseteq\prBPTIME[2^{O(k)}\cdot n^{O(1)}]$. A subtle issue is that, as $\kAvoid{\kappa}$ is a search problem with multiple solutions, there are two definitions of $\prBPP^{\kAvoid{\kappa}[k]}$: 
    \begin{compactitem}
    \item For a fixed oracle, the randomized algorithm is correct with error $\le 1/3$. 
    \item For $2/3$ fraction of random seeds $\sigma$, the algorithm (with random seed fixed to be $\sigma$) is correct for any oracle that solves $\kAvoid{\kappa}$. 
    \end{compactitem}
    It is easy to verify that \Cref{thm: adaptive-k} generalizes with the latter definition, but it is unclear whether it works for the former definition. Note that the upper bound in \cite{GLS26} works for both definitions.  
\end{remark}

\section{Non-Existence of Reductions via Cryptography}
\label{sec: non existence reductions}

\newcommand{\PGen}{\mathsf{PGen}}
\newcommand{\LGen}{\mathsf{LGen}}
\newcommand{\calP}{\mathcal{P}}
\newcommand{\cG}{\mathcal{G}}
\newcommand{\DDHGen}{\mathsf{DDH.Gen}}
\newcommand{\bbZ}{\mathbb{Z}}

We will show that there is a constant $\eps>0$ such that for every $\kappa=\kappa(n)\ge 0$, there is no polynomial-time adaptive reduction from $\CollisionAvoid$ to $\kAvoid{\kappa}$ that makes at most $L^\eps$ queries on inputs of length $L$, using the following cryptographic primitive called \emph{lossy permutations}.

\begin{definition} \label{def:lossyperm}
    A \emph{lossy permutation} consists of randomized key-generation algorithms $\PGen,\LGen$ with expected polynomial-time runtime and polynomially bounded output length, and a deterministic polynomial-time algorithm $\calP$ with the following syntax:
    \begin{compactitem}
    \item $\PGen(1^\lambda)$ outputs a key $k$ and a number $N$ in binary, and similarly $\LGen(1^\lambda)$ outputs $(k,N)$.
    \item For a given key $k$ generated above, $\calP(k,\cdot):[N]\to[N]$.
    \end{compactitem}
    It is said to be \emph{correct} if
    \begin{align*}
    & \Pr_{(k,N)\gets \PGen(1^\lambda)}[\calP(k,\cdot):[N]\to[N]\text{ is a permutation}] = 1 \tag{permutation mode}\\
    & \Pr_{(k,N)\gets \LGen(1^\lambda)}[\forall x\in[N]~\exists x'\in[N]~x\ne x'\land \calP(k,x)=\calP(k,x')] = 1 \tag{lossy mode}
    \end{align*}
It is said to be \emph{polynomially secure} (resp.~\emph{subexponentially secure}) if the key distributions $\PGen(1^\lambda)$ and $\LGen(1^\lambda)$, viewed as distributions over pairs $(k,N)$, are computationally indistinguishable against $\poly(\lambda)$-sized adversaries (resp.~$2^{\lambda^{\delta}}$-sized adversaries for a fixed $\delta\in(0,1)$).
\end{definition}

This primitive is close to well-studied primitives such as lossy trapdoor functions and lossy trapdoor permutations (see, e.g., \cite{PW08,FGKRS13}), with the following distinctions:  
\begin{compactenum}
\item Our definition does \emph{not} require a trapdoor given which it is easy to invert the function, whereas it is required for lossy trapdoor functions and permutations.\footnote{Nevertheless, lossy function and its variants with no trapdoor have been considered; see, e.g., \cite{QWW21}.}
\item Our definition requires that in the lossy mode, the function is colliding on \emph{every} input $x$, whereas lossy trapdoor functions and permutations only require that the size of the range of $\calP(k,\cdot)$ is small.\footnote{Note that this property holds if the lossy function is \emph{balanced}; see, e.g., \cite{PRS12}.}
\end{compactenum}

\begin{theorem}[non-existence of low-query reductions]\label{thm:nokarp}
    Assume that there is a correct and subexponentially secure lossy permutation $(\PGen,\LGen,\calP)$ in which both generators, on input $1^n$, always output $N=2^n$. Then there is a constant $\eps>0$ such that for every $\kappa=\kappa(n)\ge 0$, there is no polynomial-time adaptive reduction from $\CollisionAvoid$ to $\kAvoid{\kappa}$ that makes at most $L^\eps$ queries on input circuits of length $L$.
\end{theorem}

\begin{proof}
Notice that by the correctness of lossy permutations, the supports of $\PGen(1^n)$ and $\LGen(1^n)$ are disjoint. Let $\Pi_\calP=(\Pi_\YES,\Pi_\NO)$ be the promise problem where $\Pi_\YES$ is the support of $\PGen(1^n)$ and $\Pi_\NO$ is the support of $\LGen(1^n)$.\footnote{It is also worth noting that the problem $\Pi_\calP$ has been used in, say, \cite{KRRSV20}.} Let $\delta>0$ be the constant in the subexponential security of the lossy permutation. There is a constant $c\ge 1$ such that every generated key and the corresponding circuit $C_k$ have description length at most $n^c$. Fix a sufficiently small constant $\eps\in(0,\delta/c)$ and an arbitrary $\kappa=\kappa(n)\ge 0$, and assume for contradiction that there is a polynomial-time adaptive reduction from $\CollisionAvoid$ to $\kAvoid{\kappa}$ that makes at most $L^\eps$ queries on inputs of length $L$.

We observe that there is a $1$-query reduction from $\Pi_\calP$ to $\CollisionAvoid$ as follows: Given a key $k$ generated by $\PGen(1^n)$ or $\LGen(1^n)$, let $C_k:\zo^n\to\zo^n$ be the circuit computing $\calP(k,\cdot)$. Then $k\in\Pi_\YES$ iff $C_k$ is a permutation (and so solutions to $\CollisionAvoid(C_k)$ are of form $(\NonCollision,\cdot)$), and $k\in\Pi_\NO$ iff $C_k$ is colliding on every input (and so solutions to $\CollisionAvoid(C_k)$ are of form $(\NonImage,\cdot)$). As the description length of $C_k$ is at most $n^c$, composing this reduction with the assumed reduction from $\CollisionAvoid$ to $\kAvoid{\kappa}$ makes at most $n^{c\eps}$ adaptive queries. By \Cref{thm: adaptive-k}, this gives a randomized distinguisher of size $2^{O(n^{c\eps})}\cdot n^{O(1)}$. Since $c\eps<\delta$, for all sufficiently large $n$, this contradicts the $2^{n^\delta}$ security of the lossy permutation.
\end{proof}

\subsection{Constructing Lossy Permutations with Domain Size Exactly \texorpdfstring{$2^n$}{pow(2, n)}}
\label{sec: lossy perm}

We first show that lossy permutations in which the generators always output $N=2^n$, as required in \Cref{thm:nokarp}, can be constructed from lossy permutations in which the values of $N$ generated by two independent executions have a power-of-two greatest common divisor with noticeable probability.

\begin{proposition}\label{prop: Bezout}
    Let $N_1,N_2\ge 1$ and $g:=\gcd(N_1,N_2)$ such that $g\mid 2^n$ and $N_1N_2 \le g\cdot 2^n$. Then there are integers $c_1,c_2\ge 0$ such that $c_1 N_1 + c_2 N_2 = 2^n$. Moreover, there is a deterministic polynomial time algorithm that outputs a valid pair $(c_1,c_2)$ given $N_1,N_2,1^n$.
\end{proposition}

\begin{proof}
    By Bezout's theorem, there exist $b_1,b_2\in\bbZ$ such that $b_1 N_1 + b_2 N_2 = g$. As $g\mid 2^n$, the integers $b_1':=b_1\cdot 2^n/g$ and $b_2':=b_2\cdot 2^n/g$ satisfy $b_1'N_1+b_2'N_2=2^n$. Let $c_1(k)=b_1'+kN_2/g$ and $c_2(k)=b_2'-kN_1/g$ for $k\in\bbZ$. Then $c_1(k)N_1 + c_2(k)N_2 = 2^n$ for any $k\in\bbZ$. We want to argue that there is $k\in\bbZ$ such that $c_1(k),c_2(k) \ge 0$. This is equivalent to the existence of $k\in\bbZ$ such that
    \[
    -\frac{g\,b_1'}{N_2} \le k \le \frac{g\,b_2'}{N_1}.
    \]
    Note that
    \[
    \frac{g\,b_2'}{N_1} - \left(-\frac{g\,b_1'}{N_2}\right) = \frac{g(b_1'N_1 + b_2'N_2)}{N_1N_2} = \frac{g\cdot 2^n}{N_1N_2} \ge 1
    \]
    and thus such a $k$ must exist as a closed interval of length at least $1$ contains an integer. To see that there is a deterministic polynomial-time algorithm that finds $c_1,c_2$, notice that $b_1,b_2$ can be obtained via the extended Euclidean algorithm, and $k$ can be obtained by finding the smallest integer within $[-gb_1'/N_2,gb_2'/N_1]$.
\end{proof}

We will also use the following standard fact on indistinguishability of conditional distributions.

\begin{fact}\label{fact: conditioning}
    Let $\{X_\lambda\}_\lambda$ and $\{Y_\lambda\}_\lambda$ be computationally indistinguishable against $2^{\lambda^\delta}$-sized adversaries for a constant $\delta>0$, and let $E=\{E_\lambda\}_\lambda$ be a sequence of events decidable in polynomial time such that $\Pr[X_\lambda\in E_\lambda]\ge 1/q(\lambda)$ and $\Pr[Y_\lambda\in E_\lambda]\ge 1/q(\lambda)$ for a polynomial $q$. 
    
    Then, for some constant $\gamma>0$, the conditional distributions $(X_\lambda\mid X_\lambda\in E_\lambda)$ and $(Y_\lambda\mid Y_\lambda\in E_\lambda)$ are computationally indistinguishable against $2^{\lambda^{\gamma}}$-sized adversaries.
\end{fact}

\begin{lemma}\label{lem: power of two domain}
Let $(\PGen,\LGen,\calP)$ be a correct and subexponentially secure lossy permutation satisfying the following condition:
\begin{compactitem} 
\item For $\Gen\in\{\PGen,\LGen\}$, let $N(1^\lambda)$ be the algorithm that runs $\Gen(1^\lambda)\to(k,N)$ and outputs $N$; then for $N_1,N_2\gets N(1^\lambda)$ sampled using independent randomness, 
\[ 
\Pr[\gcd(N_1,N_2)\text{ is a power of two}] \ge 1/q(\lambda)
\] 
for a polynomial $q$. 
\end{compactitem} 
Then there is a correct and subexponentially secure lossy permutation $(\PGen',\LGen',\calP')$ in which both generators, on input $1^n$, always output $N'=2^n$.
\end{lemma}

\begin{proof}
Let $c\ge 1$ be a constant such that every number $N$ output by either generator satisfies $\log N\le\lambda^c$, and set $\lambda=\lfloor n^{1/(2c)}\rfloor$. Then $\lambda=n^{\Omega(1)}$ and, for all sufficiently large $n$, every such $N$ satisfies $N\le 2^{\sqrt n}\le 2^{n/2}$. The construction, in which $1^n$ (instead of $1^\lambda$) is given to the generators, works as follows:
\begin{compactitem}
\item
$\PGen'(1^n)$ samples $(k_1,N_1)\gets \PGen(1^\lambda)$ and $(k_2,N_2)\gets\PGen(1^\lambda)$ using independent randomness until $\gcd(N_1,N_2)$ is a power of two. Then $N_1N_2\le 2^n$. It outputs $k':=(k_1,k_2,N_1,N_2)$ (and $N':=2^n$).
\item $\LGen'(1^n)$ works similarly to $\PGen'(1^n)$, except that it uses $\LGen(1^\lambda)$.
\item $\calP'(k',x)$ parses $k'=(k_1,k_2,N_1,N_2)$ and works as follows. Let $c_1,c_2\ge 0$ be the integers output by the algorithm of \Cref{prop: Bezout} on input $(N_1,N_2,1^n)$, so that $c_1N_1 + c_2 N_2 = 2^n$; note that \Cref{prop: Bezout} is applicable, as $\gcd(N_1,N_2)$ is a power of two that is at most $N_1\le 2^{n/2}$ and thus divides $2^n$. We parse $x\in[2^n]$. If $x < c_1N_1$, we further write $x = u_1 + N_1 v_1$ with $u_1\in [N_1]$ and $v_1\in[c_1]$, and output $\calP(k_1,u_1) + N_1 v_1$; otherwise, we further write $x - c_1N_1 = u_2 + N_2 v_2$ with $u_2\in [N_2]$ and $v_2\in[c_2]$, and output $c_1N_1 + \calP(k_2,u_2) + N_2 v_2$.
\end{compactitem}
In other words, when $\gcd(N_1,N_2)$ is a power of two, the map $\calP'(k',x)$ views $[2^n]$ as $c_1$ consecutive blocks of length $N_1$ followed by $c_2$ consecutive blocks of length $N_2$, and applies $\calP(k_1,\cdot)$ or $\calP(k_2,\cdot)$ based on the block that $x$ falls into. From the construction, it is straightforward to see that it satisfies both permutation and lossy mode correctness.

For security, observe that the keys of $\PGen'(1^n)$ are distributed as two independent samples of $\PGen(1^\lambda)$ conditioned on the event $\mathcal{E}$ that $\gcd(N_1,N_2)$ is a power of two, and similarly for $\LGen'(1^n)$. The unconditioned distributions are subexponentially indistinguishable by the security of the lossy permutation $(\PGen,\LGen)$ and the fact that $(k_1,N_1)$, $(k_2,N_2)$ are sampled with independent randomness. As $\mathcal{E}$ is decidable in polynomial time and, by the assumed condition, occurs with probability at least $1/q(\lambda)$ under both distributions, the subexponential security of $(\PGen',\LGen',\calP')$ follows from \Cref{fact: conditioning} and the fact that $\lambda=n^{\Omega(1)}$.
\end{proof}
\newcommand{\QR}{\mathsf{QR}}
\newcommand{\BlumGen}{\mathsf{Blum.Gen}}
\newcommand{\Jacobi}[2]{\left(\tfrac{#1}{#2}\right)}

\subsection{Instantiation via Quadratic Residuosity}\label{sec: inst qr}

We now construct lossy permutations from the quadratic residuosity assumption, based on the lossy trapdoor functions of Freeman, Goldreich, Kiltz, Rosen, and Segev \cite{FGKRS13}. Recall that a \emph{Blum integer} is $N=PQ$ for distinct primes $P\equiv Q\equiv 3 \pmod 4$. We define $\BlumGen(1^\lambda)$ as the following algorithm:
\begin{compactitem}
\item Sample distinct primes $P,Q\in\{1,\dots,2^{\lambda/2}\}$ satisfying $P\equiv Q\equiv 3\pmod 4$ uniformly at random via rejection sampling, and output $N=PQ\le 2^\lambda$.
\end{compactitem}
The generator $\BlumGen$ runs in expected polynomial time, as primes congruent to $3$ modulo $4$ have positive relative density by the prime number theorem for arithmetic progressions (see, e.g., \cite[Chapter 5]{shoup09}), and primality can be tested in polynomial time \cite{AKS04}. We now state the quadratic residuosity assumption (see \cite{GM84}). 

\begin{definition}[QR]
    The subexponential quadratic residuosity assumption (QR) asserts that the following distributions are indistinguishable against $2^{\lambda^\delta}$-sized adversaries for some constant $\delta>0$:
    \begin{compactitem}
    \item $(N,\, t^2\bmod N)$ over $N\gets\BlumGen(1^\lambda)$ and uniformly random $t\in\bbZ_N^\times$,
    \item $(N,\, -t^2\bmod N)$ over $N\gets\BlumGen(1^\lambda)$ and uniformly random $t\in\bbZ_N^\times$.
    \end{compactitem}
\end{definition}

\begin{theorem}[{\cite[Theorem 3.3 and proof]{FGKRS13}}]\label{thm: qr lossy perm}
    Under the subexponential QR assumption for the generator $\BlumGen$, there is a correct and subexponentially secure lossy permutation. The domain and codomain size of the function is $N':=N-1$, where $N\gets\BlumGen(1^\lambda)$.
\end{theorem}

It remains to verify the condition in \Cref{lem: power of two domain}. We need the following lemma involving standard tools from analytic number theory, whose proof is deferred to \Cref{sec: appendix gcd}.

\begin{restatable}{lemma}{lemblumgcd}\label{lem: blum gcd}
    Let $N_1,N_2$ be independently generated by $\BlumGen(1^\lambda)$. Then, for all sufficiently large $\lambda$,
    \[
    \Pr[\gcd(N_1-1,\,N_2-1)\text{ is a power of two}] \ge 1/2.
    \]
\end{restatable}

\begin{corollary}\label{cor: qr no reduction}
    Under the subexponential QR assumption for the generator $\BlumGen$, there is a constant $\eps>0$ such that for every $\kappa=\kappa(n)\ge 0$, there is no polynomial-time adaptive reduction from $\CollisionAvoid$ to $\kAvoid{\kappa}$ that makes at most $L^\eps$ queries on inputs of length $L$.
\end{corollary}

\begin{proof}
    By \Cref{thm: qr lossy perm}, there is a correct and subexponentially secure lossy permutation. By \Cref{lem: blum gcd}, it satisfies the condition in \Cref{lem: power of two domain}. Then, by \Cref{lem: power of two domain}, there is a correct and subexponentially secure lossy permutation in which both generators, on input $1^n$, always output $N=2^n$, and the conclusion follows from \Cref{thm:nokarp}.
\end{proof}

\subsection{Instantiation via Decisional Diffie-Hellman Assumption}\label{sec: inst ddh}

We can also construct lossy permutations from the Decisional Diffie-Hellman assumption with an additional conjecture on the density of safe primes. This construction is essentially an instantiation of the lossy function construction due to Peikert and Waters \cite{PW08}; for completeness, we give a self-contained description. 

\begin{definition}[DDH \cite{DH76}]
    The subexponential Decisional Diffie-Hellman assumption (DDH) states that for a group $\cG$ of order $q$ and a generator $g\in\cG$, the following two distributions are computationally indistinguishable against $2^{\lambda^\delta}$-sized adversaries for some constant $\delta>0$:
    \begin{compactitem}
    \item $g^a,g^b,g^c$ over uniformly random $a,b,c\in\bbZ_q$,
    \item $g^a,g^b,g^{ab}$ over uniformly random $a,b\in\bbZ_q$;
    \end{compactitem}
    where $\cG,g,q$ are public parameters given to the adversary. 
\end{definition}

We consider a standard instantiation of the DDH assumption over the quadratic residue group $\QR_p=\{v^2\bmod p\mid v\in\bbZ_p^\times\}$ of $\bbZ_p^\times$ over a safe prime (i.e., $p=2q+1$ such that both $p,q$ are prime numbers). This group is also known as a Schnorr group. We define $\DDHGen(1^\lambda)$ as the following algorithm:
\begin{compactitem}
\item Sample $p\in\{1,\dots,2^\lambda\}$ uniformly at random until $p=2q+1$ where $p$ and $q$ are both odd primes. Sample an integer $1<h<p-1$ uniformly at random, and output $p$, $q$, and the generator $g=h^2\bmod p$ of the subgroup $\QR_p$. 
\end{compactitem}
We further assume that the generator $\DDHGen$ runs in expected polynomial time, or equivalently, safe primes are \emph{dense} in the following sense.

\begin{conjecture}\label{conj: safe prime density}
There is a constant $c>0$ such that for every sufficiently large $x$, the number of safe primes $p\le x$ is at least $x/(\log x)^{c}$.
\end{conjecture}

We note that \Cref{conj: safe prime density} is considerably weaker than widely-believed conjectures regarding density of safe primes; indeed, the Bateman--Horn heuristic \cite{BH62} predicts that the number of safe primes up to $x$ is $(C+o(1))\cdot x/(\ln x)^2$ for an explicit constant $C>0$ (see, e.g., \cite[Section 5.5]{shoup09}). It is also worth noting that it remains open to prove that there are infinitely many safe primes. 

We show that the group admits an efficient encoding property required for our construction. 

\begin{proposition}\label{prop:encoding}
    There is a deterministic polynomial-time algorithm $E$ such that for every safe prime $p=2q+1$ with $q$ odd, $E(p,\cdot):\QR_p\to\bbZ_q$ is a bijection.
\end{proposition}

\begin{proof}
Since $q$ is odd, we have $p=2q+1\equiv 3\pmod 4$, and hence square roots modulo $p$ can be computed explicitly: for every $u\in\QR_p$, the element $x_0:=u^{(p+1)/4}\bmod p$ satisfies $x_0^2\equiv u^{(p+1)/2}=u^{(p-1)/2}\cdot u\equiv u\pmod{p}$. Note that $u\in\QR_p$ can be verified using Euler's criterion $u^{(p-1)/2}\equiv 1\pmod p$. On input $u\in\QR_p$, the algorithm $E$ computes $x_0:=u^{(p+1)/4}\bmod p$, sets $x:=\min(x_0,\,p-x_0)$, and outputs $x-1\in\bbZ_q$; note that $x\in\{1,\dots,q\}$, as the two square roots $x_0$ and $p-x_0$ of $u$ are distinct and sum to $2q+1$. The map is injective, as $x$ determines $u=x^2\bmod p$; it is surjective, as for every $x\in\{1,\dots,q\}$ the element $u:=x^2\bmod p$ lies in $\QR_p$ and satisfies $\min(x,p-x)=x$. Hence the function $E(p,\cdot):\QR_p\to\bbZ_q$ is a bijection.
\end{proof}

Now we are ready to construct a lossy permutation from the DDH assumption. Let $\lambda$ be the security parameter. The algorithms $\PGen,\LGen,\calP$ are implemented as follows.
\begin{compactitem}
\item $\PGen(1^\lambda)$: Generate $(p,q,g)$ by running $\DDHGen(1^\lambda)$, and sample $a,b,c\in\bbZ_q$ randomly until $c\ne ab$. Output $k=(q,g,g^a,g^b,g^c)$ and $N=q^2$.
\item $\LGen(1^\lambda)$: Generate $(p,q,g)$ by running $\DDHGen(1^\lambda)$, and sample $a,b\in\bbZ_q$ randomly. Output $k=(q,g,g^a,g^b,g^{ab})$ and $N=q^2$.
\item $\calP(k,\cdot)$: Parse $k$ as $(q,g_{00},g_{01},g_{10},g_{11})$ and let $p:=2q+1$. Given any $z\in [N]$, it works as follows:
\begin{compactitem}
\item (\emph{Parse}): Parse $z$ as $(x,y):=(\lfloor z/q\rfloor,\; z\bmod q)\in\bbZ_q\times\bbZ_q$.
\item (\emph{Encrypt}): Compute $w_0 := g_{00}^{x}\cdot g_{01}^{y}$ and $w_1 := g_{10}^{x}\cdot g_{11}^{y}$.
\item (\emph{Encode}): Output $q\cdot E(p,w_0)+E(p,w_1)\in[N]$.
\end{compactitem}
\end{compactitem}

Under \Cref{conj: safe prime density}, this construction satisfies the condition in \Cref{lem: power of two domain}. Indeed, if we sample $(p_1,q_1,g_1)$ and $(p_2,q_2,g_2)$ from $\DDHGen(1^\lambda)$ on independent randomness and let $N_1=q_1^2$ and $N_2=q_2^2$, then, since $q_1$ and $q_2$ are primes, $\Pr[\gcd(N_1,N_2)\ne 1] = \Pr[q_1=q_2] \le 2^{-\Omega(\lambda)}$ by \Cref{conj: safe prime density}.

\begin{proposition}[correctness]\label{prop: ddh correctness}
    The construction above is a correct lossy permutation.
\end{proposition}
\begin{proof}
    In the permutation mode, the generator $\PGen$ samples $a,b,c\in\bbZ_q$ uniformly at random until $c\ne ab$, and outputs $(g_{00},g_{01},g_{10},g_{11})=(g,g^a,g^b,g^c)$. Then the mapping $(x,y)\mapsto (w_0,w_1)$ is bijective, as $w_0 = g^{x+ay}$, $w_1 = g^{bx+cy}$, and
    \[
    (x,y)\mapsto \begin{pmatrix}
        1 & a \\ b & c
    \end{pmatrix}\begin{pmatrix}
        x \\ y
    \end{pmatrix}\bmod q
    \]
    is a bijection (as its determinant $c-ab\not\equiv 0\pmod q$). Subsequently, $\calP(k,\cdot)$ is bijective as the encoding function $E(p,\cdot)$ is also bijective.

    In the lossy mode, the generator $\LGen$ samples $a,b\in\bbZ_q$ and outputs $(g_{00},g_{01},g_{10},g_{11})=(g,g^a,g^b,g^{ab})$. Then for every input $z\in[N]$ to $\calP(k,\cdot)$, letting $x,y$ be parsed from $z$, we can see that
    \[
    w_1 = g^{bx+aby} = g^{b(x+ay)} = w_0^b.
    \]
    As a result, we can define $x'=x+a,y'=y-1$ such that
    \[
    (g^{x+ay},g^{bx+aby}) = (g^{x'+ay'},g^{bx'+aby'}).
    \]
    Subsequently, for the string $z'$ parsed to $(x',y')$, we have $\calP(k,z)=\calP(k,z')$, and $z'\ne z$ since $y'=y-1\ne y$ in $\bbZ_q$, satisfying correctness in lossy mode.
\end{proof}

\begin{proposition}[security]\label{prop: ddh security}
    Under the subexponential DDH assumption for the generator $\DDHGen$ and Conjecture \ref{conj: safe prime density}, the construction $(\PGen,\LGen,\calP)$ is a subexponentially secure lossy permutation.
\end{proposition}

\begin{proof}[Proof Sketch]
    Since $N=q^2$ is determined by the key $k=(q,g_{00},g_{01},g_{10},g_{11})$, it suffices to prove the indistinguishability of keys generated by $\PGen$ and $\LGen$. We prove this by a standard hybrid argument:
    \begin{compactitem}
    \item Let $\cH_0$ be the distribution $(q,g,g^a,g^b,g^c)\gets\PGen(1^\lambda)$ from the permutation-mode generator.
    \item Let $\cH_1$ be the distribution $(q,g,g^a,g^b,g^c)$ from the permutation-mode generator, except that we do not require $c\ne ab$. Note that $\cH_0$ is statistically close to $\cH_1$. More specifically, the statistical distance is $\Pr[c=ab]=\Ex[1/q]$, which is negligible in $\lambda$; this is because $q=(p-1)/2$ and $p$ is a randomly sampled safe prime satisfying $p\le 2^\lambda$, and by \Cref{conj: safe prime density}, $p\ge 2^{\lambda/2}$ with high probability. 
    \item Let $\cH_2$ be the distribution $(q,g,g^a,g^b,g^{ab})\gets\LGen(1^\lambda)$ from the lossy-mode generator. Note that $\cH_2\approx\cH_1$ by the DDH assumption, as $(q,g)$ and the exponents $a,b,c$ use independent random seeds.
    \end{compactitem}
    This completes the proof.
\end{proof}

\begin{corollary}\label{cor: ddh no reduction}
    Under the subexponential DDH assumption for the generator $\DDHGen$ and \Cref{conj: safe prime density}, there is a constant $\eps>0$ such that for every $\kappa=\kappa(n)\ge 0$, there is no polynomial-time adaptive reduction from $\CollisionAvoid$ to $\kAvoid{\kappa}$ making at most $L^\eps$ queries on inputs of length $L$.
\end{corollary}

\begin{proof}
   By \Cref{prop: ddh correctness} and \Cref{prop: ddh security}, the construction above is a correct and subexponentially secure lossy permutation, and, as noted above, it satisfies the condition in \Cref{lem: power of two domain}. Then, by \Cref{lem: power of two domain}, there is a correct and subexponentially secure lossy permutation in which both generators, on input $1^n$, always output $N=2^n$, and the conclusion follows from \Cref{thm:nokarp}.
\end{proof}

\subsection*{Acknowledgement}

\ifanonymous
\else
We thank Liyan Chen for proposing the use of DDH to construct lossy permutations. We also thank Surendra Ghentiyala and Zeyong Li for helpful discussions regarding the result $\P^\Avoid\subseteq\AM\cap\coAM$ in \cite{GLS26} and some open problems related to it.

Jiatu Li is supported by a fellowship from MIT Schwarzman College of Computing. Tianqi Yang is supported in part by NSF Grant CCF-2106429, CCF-2211238, CCF-2212136, CCF-2312242, an Amazon Research Award, and a Google CyberNYC grant.
\fi

\subsection*{AI Methodology}

Generative AI tools, including OpenAI GPT 5.6 and Claude Fable 5 and Opus 5, are used in the research project for brainstorming, writing (including figures), and proofreading.

The starting point of the project is an early observation of authors (before AI exposure) that a slightly weaker version of \Cref{thm: main} can be proved using two-source dispersers. With a brief goal of identifying generalization and limitation of this result, authors investigated related problems with help of Generative AI tools. Throughout the project, AI tools help with the following progresses.
\begin{compactitem}
\item The proof idea of \Cref{thm: main} via pairwise-independent hash function is proposed by GPT 5.6. \Cref{thm:t-source-disperser} is discovered through interaction with GPT 5.6. 
\item The initial proof idea of \Cref{thm: one query BPP} is obtained during interaction with Claude Fable 5. Given this result and a generalization to multiple nonadaptive queries from the authors as a prompt, \Cref{thm: adaptive-k} is obtained by GPT 5.6. 
\item The trick of constructing lossy permutation with domain size exactly $2^n$ via \Cref{prop: Bezout} is proposed by Fable 5 as asked by authors. 
\item The initial proof of \Cref{lem: blum gcd} is obtained by Claude Fable 5 and GPT 5.6. Authors (through interaction with LLMs) simplified the proof and improved the presentation.
\end{compactitem}
Claude Fable 5, Opus 5, and GPT 5.6 are also used to verify proofs, draft the proof of theorems with given proof outlines, set parameters, and proofread the paper. 

\printbibliography

@article{Vadhan12,
  author       = {Salil P. Vadhan},
  title        = {Pseudorandomness},
  journal      = {Found. Trends Theor. Comput. Sci.},
  volume       = {7},
  number       = {1-3},
  pages        = {1--336},
  year         = {2012},
  url          = {https://doi.org/10.1561/0400000010},
  doi          = {10.1561/0400000010},
  bibsource    = {dblp computer science bibliography, https://dblp.org}
}

@inproceedings{KRRSV20,
  author       = {Inbar Kaslasi and
                  Guy N. Rothblum and
                  Ron D. Rothblum and
                  Adam Sealfon and
                  Prashant Nalini Vasudevan},
  editor       = {Rafael Pass and
                  Krzysztof Pietrzak},
  title        = {Batch Verification for Statistical Zero Knowledge Proofs},
  booktitle    = {Theory of Cryptography - 18th International Conference, {TCC} 2020,
                  Durham, NC, USA, November 16-19, 2020, Proceedings, Part {II}},
  series       = {Lecture Notes in Computer Science},
  volume       = {12551},
  pages        = {139--167},
  publisher    = {Springer},
  year         = {2020},
  url          = {https://doi.org/10.1007/978-3-030-64378-2\_6},
  doi          = {10.1007/978-3-030-64378-2\_6},
  bibsource    = {dblp computer science bibliography, https://dblp.org}
}

@article{DH76,
  author       = {Whitfield Diffie and
                  Martin E. Hellman},
  title        = {New directions in cryptography},
  journal      = {{IEEE} Trans. Inf. Theory},
  volume       = {22},
  number       = {6},
  pages        = {644--654},
  year         = {1976},
  url          = {https://doi.org/10.1109/TIT.1976.1055638},
  doi          = {10.1109/TIT.1976.1055638},
  bibsource    = {dblp computer science bibliography, https://dblp.org}
}

@article{GM84,
  author       = {Shafi Goldwasser and
                  Silvio Micali},
  title        = {Probabilistic Encryption},
  journal      = {J. Comput. Syst. Sci.},
  volume       = {28},
  number       = {2},
  pages        = {270--299},
  year         = {1984},
  url          = {https://doi.org/10.1016/0022-0000(84)90070-9},
  doi          = {10.1016/0022-0000(84)90070-9},
  bibsource    = {dblp computer science bibliography, https://dblp.org}
}

@article{AH91,
  author       = {William Aiello and
                  Johan H{\aa}stad},
  title        = {Statistical Zero-Knowledge Languages can be Recognized in Two Rounds},
  journal      = {J. Comput. Syst. Sci.},
  volume       = {42},
  number       = {3},
  pages        = {327--345},
  year         = {1991},
  url          = {https://doi.org/10.1016/0022-0000(91)90006-Q},
  doi          = {10.1016/0022-0000(91)90006-Q},
  bibsource    = {dblp computer science bibliography, https://dblp.org}
}

@article{Fortnow89,
  author       = {Lance Fortnow},
  title        = {The Complexity of Perfect Zero-Knowledge},
  journal      = {Adv. Comput. Res.},
  volume       = {5},
  pages        = {327--343},
  year         = {1989},
  bibsource    = {dblp computer science bibliography, https://dblp.org}
}

@inproceedings{PRS12,
  author       = {Krzysztof Pietrzak and
                  Alon Rosen and
                  Gil Segev},
  editor       = {Ronald Cramer},
  title        = {Lossy Functions Do Not Amplify Well},
  booktitle    = {Theory of Cryptography - 9th Theory of Cryptography Conference, {TCC}
                  2012, Taormina, Sicily, Italy, March 19-21, 2012. Proceedings},
  series       = {Lecture Notes in Computer Science},
  volume       = {7194},
  pages        = {458--475},
  publisher    = {Springer},
  year         = {2012},
  url          = {https://doi.org/10.1007/978-3-642-28914-9\_26},
  doi          = {10.1007/978-3-642-28914-9\_26},
  bibsource    = {dblp computer science bibliography, https://dblp.org}
}

@inproceedings{QWW21,
  author       = {Willy Quach and
                  Brent Waters and
                  Daniel Wichs},
  editor       = {Tal Malkin and
                  Chris Peikert},
  title        = {Targeted Lossy Functions and Applications},
  booktitle    = {Advances in Cryptology - {CRYPTO} 2021 - 41st Annual International
                  Cryptology Conference, {CRYPTO} 2021, Virtual Event, August 16-20,
                  2021, Proceedings, Part {IV}},
  series       = {Lecture Notes in Computer Science},
  volume       = {12828},
  pages        = {424--453},
  publisher    = {Springer},
  year         = {2021},
  url          = {https://doi.org/10.1007/978-3-030-84259-8\_15},
  doi          = {10.1007/978-3-030-84259-8\_15},
  bibsource    = {dblp computer science bibliography, https://dblp.org}
}

@inproceedings{GP17,
  author       = {Paul W. Goldberg and
                  Christos H. Papadimitriou},
  editor       = {Dimitris Fotakis and
                  Aris Pagourtzis and
                  Vangelis Th. Paschos},
  title        = {{TFNP:} An Update},
  booktitle    = {Algorithms and Complexity - 10th International Conference, {CIAC}
                  2017, Athens, Greece, May 24-26, 2017, Proceedings},
  series       = {Lecture Notes in Computer Science},
  volume       = {10236},
  pages        = {3--9},
  year         = {2017},
  url          = {https://doi.org/10.1007/978-3-319-57586-5\_1},
  doi          = {10.1007/978-3-319-57586-5\_1},
  bibsource    = {dblp computer science bibliography, https://dblp.org}
}

@inproceedings{PW08,
  title={Lossy trapdoor functions and their applications},
  author={Peikert, Chris and Waters, Brent},
  booktitle={Proceedings of the fortieth annual ACM symposium on Theory of computing},
  pages={187--196},
  year={2008},
  publisher={ACM},
  doi={10.1145/1374376.1374406}
}

@book{shoup09,
  title={A computational introduction to number theory and algebra},
  author={Shoup, Victor},
  year={2009},
  publisher={Cambridge university press}
}

@article{BH62,
  author       = {Paul T. Bateman and Roger A. Horn},
  title        = {A heuristic asymptotic formula concerning the distribution of prime numbers},
  journal      = {Mathematics of Computation},
  volume       = {16},
  number       = {79},
  pages        = {363--367},
  year         = {1962},
  doi          = {10.1090/S0025-5718-1962-0148632-7}
}

@article{FGKRS13,
  author       = {David Mandell Freeman and Oded Goldreich and Eike Kiltz and Alon Rosen and Gil Segev},
  title        = {More Constructions of Lossy and Correlation-Secure Trapdoor Functions},
  journal      = {Journal of Cryptology},
  volume       = {26},
  number       = {1},
  pages        = {39--74},
  year         = {2013},
  doi          = {10.1007/s00145-011-9112-3}
}

@book{MV07,
  author       = {Hugh L. Montgomery and Robert C. Vaughan},
  title        = {Multiplicative Number Theory {I}: Classical Theory},
  series       = {Cambridge Studies in Advanced Mathematics},
  volume       = {97},
  publisher    = {Cambridge University Press},
  address      = {Cambridge},
  year         = {2007},
  doi          = {10.1017/CBO9780511618314}
}

@article{AKS04,
  author       = {Manindra Agrawal and Neeraj Kayal and Nitin Saxena},
  title        = {{PRIMES} is in {P}},
  journal      = {Annals of Mathematics},
  volume       = {160},
  number       = {2},
  pages        = {781--793},
  year         = {2004}
}

@inproceedings{GLS26,
  author       = {Surendra Ghentiyala and
                  Zeyong Li and
                  Noah Stephens{-}Davidowitz},
  editor       = {Aditya Bhaskara and
                  Artur Czumaj},
  title        = {Range Avoidance, Arthur-Merlin, and {TFNP}},
  booktitle    = {Proceedings of the 58th Annual {ACM} Symposium on Theory of Computing,
                  {STOC} 2026, Salt Lake City, UT, USA, June 22-26, 2026},
  pages        = {1925--1936},
  publisher    = {{ACM}},
  year         = {2026},
  url          = {https://doi.org/10.1145/3798129.3800898},
  doi          = {10.1145/3798129.3800898},
  bibsource    = {dblp computer science bibliography, https://dblp.org}
}

@inproceedings{KKMP21,
  author    = {Robert Kleinberg and Oliver Korten and Daniel Mitropolsky and Christos H. Papadimitriou},
  title     = {Total Functions in the Polynomial Hierarchy},
  booktitle = {12th Innovations in Theoretical Computer Science Conference (ITCS 2021)},
  series    = {Leibniz International Proceedings in Informatics (LIPIcs)},
  volume    = {185},
  pages     = {44:1--44:18},
  publisher = {Schloss Dagstuhl--Leibniz-Zentrum f{\"u}r Informatik},
  year      = {2021},
  doi       = {10.4230/LIPIcs.ITCS.2021.44}
}

@article{Jerabek04,
  author  = {Emil Je{\v r}{\'a}bek},
  title   = {Dual Weak Pigeonhole Principle, Boolean Complexity, and Derandomization},
  journal = {Annals of Pure and Applied Logic},
  volume  = {129},
  number  = {1--3},
  pages   = {1--37},
  year    = {2004},
  doi     = {10.1016/j.apal.2003.12.003}
}

@article{Krajicek04,
  author  = {Jan Kraj{\'{\i}}{\v{c}}ek},
  title   = {Dual Weak Pigeonhole Principle, Pseudo-Surjective Functions, and Provability of Circuit Lower Bounds},
  journal = {The Journal of Symbolic Logic},
  volume  = {69},
  number  = {1},
  pages   = {265--286},
  year    = {2004},
  doi     = {10.2178/jsl/1080938841}
}

@inproceedings{Korten21,
  author    = {Oliver Korten},
  title     = {The Hardest Explicit Construction},
  booktitle = {62nd IEEE Annual Symposium on Foundations of Computer Science (FOCS 2021)},
  pages     = {433--444},
  publisher = {IEEE},
  year      = {2021},
  doi       = {10.1109/FOCS52979.2021.00051}
}

@inproceedings{RSW22,
  author    = {Hanlin Ren and Rahul Santhanam and Zhikun Wang},
  title     = {On the Range Avoidance Problem for Circuits},
  booktitle = {63rd IEEE Annual Symposium on Foundations of Computer Science (FOCS 2022)},
  pages     = {640--650},
  publisher = {IEEE},
  year      = {2022},
  doi       = {10.1109/FOCS54457.2022.00067}
}

@inproceedings{GLW22,
  author    = {Venkatesan Guruswami and Xin Lyu and Xiuhan Wang},
  title     = {Range Avoidance for Low-Depth Circuits and Connections to Pseudorandomness},
  booktitle = {Approximation, Randomization, and Combinatorial Optimization. Algorithms and Techniques (APPROX/RANDOM 2022)},
  series    = {Leibniz International Proceedings in Informatics (LIPIcs)},
  volume    = {245},
  pages     = {20:1--20:21},
  publisher = {Schloss Dagstuhl--Leibniz-Zentrum f{\"u}r Informatik},
  year      = {2022},
  doi       = {10.4230/LIPIcs.APPROX/RANDOM.2022.20}
}

@inproceedings{GGNS23,
  author    = {Karthik Gajulapalli and Alexander Golovnev and Satyajeet Nagargoje and Sidhant Saraogi},
  title     = {Range Avoidance for Constant Depth Circuits: Hardness and Algorithms},
  booktitle = {Approximation, Randomization, and Combinatorial Optimization. Algorithms and Techniques (APPROX/RANDOM 2023)},
  series    = {Leibniz International Proceedings in Informatics (LIPIcs)},
  volume    = {275},
  pages     = {65:1--65:18},
  publisher = {Schloss Dagstuhl--Leibniz-Zentrum f{\"u}r Informatik},
  year      = {2023},
  doi       = {10.4230/LIPIcs.APPROX/RANDOM.2023.65}
}

@inproceedings{CHLR23,
  author    = {Yeyuan Chen and Yizhi Huang and Jiatu Li and Hanlin Ren},
  title     = {Range Avoidance, Remote Point, and Hard Partial Truth Table via Satisfying-Pairs Algorithms},
  booktitle = {Proceedings of the 55th Annual ACM Symposium on Theory of Computing (STOC 2023)},
  pages     = {1058--1066},
  publisher = {ACM},
  year      = {2023},
  doi       = {10.1145/3564246.3585147}
}

@inproceedings{ILW23,
  author    = {Rahul Ilango and Jiatu Li and R. Ryan Williams},
  title     = {Indistinguishability Obfuscation, Range Avoidance, and Bounded Arithmetic},
  booktitle = {Proceedings of the 55th Annual ACM Symposium on Theory of Computing (STOC 2023)},
  pages     = {1076--1089},
  publisher = {ACM},
  year      = {2023},
  doi       = {10.1145/3564246.3585187}
}

@inproceedings{ChenLi24,
  author    = {Yilei Chen and Jiatu Li},
  title     = {Hardness of Range Avoidance and Remote Point for Restricted Circuits via Cryptography},
  booktitle = {Proceedings of the 56th Annual ACM Symposium on Theory of Computing (STOC 2024)},
  pages     = {620--629},
  publisher = {ACM},
  year      = {2024},
  doi       = {10.1145/3618260.3649602}
}

@article{CGLOSS24,
  author  = {Eldon Chung and Alexander Golovnev and Zeyong Li and Maciej Obremski and Sidhant Saraogi and Noah Stephens-Davidowitz},
  title   = {The Hardness of Range Avoidance for Randomized Algorithms Implies Minicrypt},
  journal = {Electronic Colloquium on Computational Complexity},
  volume  = {TR23-193, Revision 1},
  year    = {2024},
  url     = {https://eccc.weizmann.ac.il/report/2023/193/}
}

@inproceedings{JLRX24,
  author    = {Siddhartha Jain and Jiawei Li and Robert Robere and Zhiyang Xun},
  title     = {On Pigeonhole Principles and Ramsey in {TFNP}},
  booktitle = {65th IEEE Annual Symposium on Foundations of Computer Science (FOCS 2024)},
  pages     = {406--428},
  publisher = {IEEE},
  year      = {2024},
  doi       = {10.1109/FOCS61266.2024.00033}
}

@inproceedings{BGS25,
  author    = {Huck Bennett and Surendra Ghentiyala and Noah Stephens{-}Davidowitz},
  title     = {The More the Merrier! {O}n Total Coding and Lattice Problems and the Complexity of Finding Multicollisions},
  booktitle = {16th Innovations in Theoretical Computer Science Conference (ITCS 2025)},
  series    = {Leibniz International Proceedings in Informatics (LIPIcs)},
  volume    = {325},
  pages     = {14:1--14:22},
  publisher = {Schloss Dagstuhl--Leibniz-Zentrum f{\"u}r Informatik},
  year      = {2025},
  doi       = {10.4230/LIPIcs.ITCS.2025.14}
}

@inproceedings{KP24,
  author    = {Oliver Korten and Toniann Pitassi},
  title     = {Strong vs. Weak Range Avoidance and the Linear Ordering Principle},
  booktitle = {65th IEEE Annual Symposium on Foundations of Computer Science (FOCS 2024)},
  pages     = {1388--1407},
  publisher = {IEEE},
  year      = {2024},
  doi       = {10.1109/FOCS61266.2024.00089}
}

@inproceedings{LORS24,
  author    = {Zhenjian Lu and Igor C. Oliveira and Hanlin Ren and Rahul Santhanam},
  title     = {On the Complexity of Avoiding Heavy Elements},
  booktitle = {65th IEEE Annual Symposium on Foundations of Computer Science (FOCS 2024)},
  pages     = {2403--2412},
  publisher = {IEEE},
  year      = {2024},
  doi       = {10.1109/FOCS61266.2024.00140}
}

@inproceedings{FIM25,
  author    = {Noah Fleming and Deniz Imrek and Christophe Marciot},
  title     = {Provably Total Functions in the Polynomial Hierarchy},
  booktitle = {40th Computational Complexity Conference (CCC 2025)},
  series    = {Leibniz International Proceedings in Informatics (LIPIcs)},
  volume    = {339},
  pages     = {28:1--28:40},
  publisher = {Schloss Dagstuhl--Leibniz-Zentrum f{\"u}r Informatik},
  year      = {2025},
  doi       = {10.4230/LIPIcs.CCC.2025.28}
}

@article{Korten25Survey,
  author  = {Oliver Korten},
  title   = {Range Avoidance and the Complexity of Explicit Constructions},
  journal = {Bulletin of the European Association for Theoretical Computer Science},
  volume  = {145},
  pages   = {94--134},
  year    = {2025},
  url     = {https://bulletin.eatcs.org/index.php/beatcs/article/view/825}
}

@inproceedings{KPI25,
  author    = {Oliver Korten and Toniann Pitassi and Russell Impagliazzo},
  title     = {Stronger Cell Probe Lower Bounds via Local {PRG}s},
  booktitle = {66th IEEE Annual Symposium on Foundations of Computer Science (FOCS 2025)},
  pages     = {2480--2504},
  publisher = {IEEE},
  year      = {2025},
  doi       = {10.1109/FOCS63196.2025.00130}
}

@inproceedings{HLZ26,
  author    = {Shengtang Huang and Xin Li and Yan Zhong},
  title     = {Range Avoidance and Remote Point: New Algorithms and Hardness},
  booktitle = {17th Innovations in Theoretical Computer Science Conference (ITCS 2026)},
  series    = {Leibniz International Proceedings in Informatics (LIPIcs)},
  volume    = {362},
  pages     = {79:1--79:19},
  publisher = {Schloss Dagstuhl--Leibniz-Zentrum f{\"u}r Informatik},
  year      = {2026},
  doi       = {10.4230/LIPIcs.ITCS.2026.79}
}

@inproceedings{RWZ26,
  author    = {Hanlin Ren and Yichuan Wang and Yan Zhong},
  title     = {Hardness of Range Avoidance and Proof Complexity Generators from Demi-Bits},
  booktitle = {17th Innovations in Theoretical Computer Science Conference (ITCS 2026)},
  series    = {Leibniz International Proceedings in Informatics (LIPIcs)},
  volume    = {362},
  pages     = {111:1--111:25},
  publisher = {Schloss Dagstuhl--Leibniz-Zentrum f{\"u}r Informatik},
  year      = {2026},
  doi       = {10.4230/LIPIcs.ITCS.2026.111}
}

@inproceedings{FGJLRSY26,
  author    = {Noah Fleming and Stefan Grosser and Siddhartha Jain and Jiawei Li and Hanlin Ren and Morgan Shirley and Weiqiang Yuan},
  title     = {Total Search Problems in {ZPP}},
  booktitle = {17th Innovations in Theoretical Computer Science Conference (ITCS 2026)},
  series    = {Leibniz International Proceedings in Informatics (LIPIcs)},
  volume    = {362},
  pages     = {60:1--60:26},
  publisher = {Schloss Dagstuhl--Leibniz-Zentrum f{\"u}r Informatik},
  year      = {2026},
  doi       = {10.4230/LIPIcs.ITCS.2026.60}
}

@article{DBLP:journals/jacm/ChenHLR26,
  author       = {Lijie Chen and
                  Shuichi Hirahara and
                  Zeyong Li and
                  Hanlin Ren},
  title        = {Symmetric Exponential Time Requires Near-Maximum Circuit Size},
  journal      = {J. {ACM}},
  volume       = {73},
  number       = {1},
  pages        = {4:1--4:21},
  year         = {2026},
  url          = {https://doi.org/10.1145/3778166},
  doi          = {10.1145/3778166},
  bibsource    = {dblp computer science bibliography, https://dblp.org}
}

@inproceedings{DBLP:conf/stoc/Li24,
  author       = {Zeyong Li},
  editor       = {Bojan Mohar and
                  Igor Shinkar and
                  Ryan O'Donnell},
  title        = {Symmetric Exponential Time Requires Near-Maximum Circuit Size: Simplified,
                  Truly Uniform},
  booktitle    = {Proceedings of the 56th Annual {ACM} Symposium on Theory of Computing,
                  {STOC} 2024, Vancouver, BC, Canada, June 24-28, 2024},
  pages        = {2000--2007},
  publisher    = {{ACM}},
  year         = {2024},
  url          = {https://doi.org/10.1145/3618260.3649615},
  doi          = {10.1145/3618260.3649615},
  bibsource    = {dblp computer science bibliography, https://dblp.org}
}

@inproceedings{DBLP:conf/stoc/0001LL25,
  author       = {Lijie Chen and
                  Jiatu Li and
                  Jingxun Liang},
  editor       = {Michal Kouck{\'{y}} and
                  Nikhil Bansal},
  title        = {Maximum Circuit Lower Bounds for Exponential-Time Arthur Merlin},
  booktitle    = {Proceedings of the 57th Annual {ACM} Symposium on Theory of Computing,
                  {STOC} 2025, Prague, Czechia, June 23-27, 2025},
  pages        = {1348--1358},
  publisher    = {{ACM}},
  year         = {2025},
  url          = {https://doi.org/10.1145/3717823.3718224},
  doi          = {10.1145/3717823.3718224},
  bibsource    = {dblp computer science bibliography, https://dblp.org}
}

@article{DBLP:journals/corr/abs-2607-09963,
  author       = {Hanlin Ren and
                  Ryan Williams},
  title        = {Near-Maximum Circuit Lower Bounds for Exponential Time with Merlin-Arthur
                  Queries},
  journal      = {CoRR},
  volume       = {abs/2607.09963},
  year         = {2026},
  url          = {https://doi.org/10.48550/arXiv.2607.09963},
  doi          = {10.48550/ARXIV.2607.09963},
  eprinttype   = {arXiv},
  eprint       = {2607.09963},
  bibsource    = {dblp computer science bibliography, https://dblp.org}
}

@article{SV03,
  author       = {Amit Sahai and
                  Salil P. Vadhan},
  title        = {A complete problem for statistical zero knowledge},
  journal      = {J. {ACM}},
  volume       = {50},
  number       = {2},
  pages        = {196--249},
  year         = {2003},
  url          = {https://doi.org/10.1145/636865.636868},
  doi          = {10.1145/636865.636868},
  bibsource    = {dblp computer science bibliography, https://dblp.org}
}

@article{Ilango25,
  author       = {Rahul Ilango},
  title        = {The Oracle Derandomization Hypothesis is False (And More) Assuming
                  No Natural Proofs},
  journal      = {Electron. Colloquium Comput. Complex.},
  volume       = {{TR25}},
  eid          = {{TR25-190}},
  year         = {2025},
  url          = {https://eccc.weizmann.ac.il/report/2025/190},
  eprinttype   = {ECCC},
  eprint       = {TR25-190},
  bibsource    = {dblp computer science bibliography, https://dblp.org}
}

@book{AB09,
  author       = {Sanjeev Arora and
                  Boaz Barak},
  title        = {Computational Complexity - {A} Modern Approach},
  publisher    = {Cambridge University Press},
  year         = {2009},
  url          = {http://www.cambridge.org/catalogue/catalogue.asp?isbn=9780521424264},
  isbn         = {978-0-521-42426-4},
  bibsource    = {dblp computer science bibliography, https://dblp.org}
}

@book{Goldreich01,
  author       = {Oded Goldreich},
  title        = {The Foundations of Cryptography - Volume 1: Basic Techniques},
  publisher    = {Cambridge University Press},
  year         = {2001},
  url          = {http://www.wisdom.weizmann.ac.il/\%7Eoded/foc-vol1.html},
  doi          = {10.1017/CBO9780511546891},
  isbn         = {0-521-79172-3},
  bibsource    = {dblp computer science bibliography, https://dblp.org}
}

@book{Goldreich04,
  author       = {Oded Goldreich},
  title        = {The Foundations of Cryptography - Volume 2: Basic Applications},
  publisher    = {Cambridge University Press},
  year         = {2004},
  url          = {http://www.wisdom.weizmann.ac.il/\%7Eoded/foc-vol2.html},
  doi          = {10.1017/CBO9780511721656},
  isbn         = {0-521-83084-2},
  bibsource    = {dblp computer science bibliography, https://dblp.org}
}

@book{Goldreich08,
  author       = {Oded Goldreich},
  title        = {Computational complexity - a conceptual perspective},
  publisher    = {Cambridge University Press},
  year         = {2008},
  url          = {https://doi.org/10.1017/CBO9780511804106},
  doi          = {10.1017/CBO9780511804106},
  isbn         = {978-0-521-88473-0},
  bibsource    = {dblp computer science bibliography, https://dblp.org}
}

@inproceedings{DBLP:conf/approx/MekaRZ14,
  author       = {Raghu Meka and
                  Omer Reingold and
                  Yuan Zhou},
  editor       = {Klaus Jansen and
                  Jos{\'{e}} D. P. Rolim and
                  Nikhil R. Devanur and
                  Cristopher Moore},
  title        = {Deterministic Coupon Collection and Better Strong Dispersers},
  booktitle    = {Approximation, Randomization, and Combinatorial Optimization. Algorithms
                  and Techniques, {APPROX/RANDOM} 2014, Barcelona, Spain, September
                  4-6, 2014},
  series       = {LIPIcs},
  volume       = {28},
  pages        = {872--884},
  publisher    = {Schloss Dagstuhl - Leibniz-Zentrum f{\"{u}}r Informatik},
  year         = {2014},
  url          = {https://doi.org/10.4230/LIPIcs.APPROX-RANDOM.2014.872},
  doi          = {10.4230/LIPICS.APPROX-RANDOM.2014.872},
  bibsource    = {dblp computer science bibliography, https://dblp.org}
}

@article{DBLP:journals/siamcomp/Cohen21,
  author       = {Gil Cohen},
  title        = {Two-Source Dispersers for Polylogarithmic Entropy and Improved Ramsey
                  Graphs},
  journal      = {{SIAM} J. Comput.},
  volume       = {50},
  number       = {3},
  pages        = {STOC16-30--STOC16-67},
  year         = {2021},
  url          = {https://doi.org/10.1137/16M1096219},
  doi          = {10.1137/16M1096219},
  bibsource    = {dblp computer science bibliography, https://dblp.org}
}

@article{DBLP:journals/jacm/BarakKSSW10,
  author       = {Boaz Barak and
                  Guy Kindler and
                  Ronen Shaltiel and
                  Benny Sudakov and
                  Avi Wigderson},
  title        = {Simulating independence: New constructions of condensers, ramsey graphs,
                  dispersers, and extractors},
  journal      = {J. {ACM}},
  volume       = {57},
  number       = {4},
  pages        = {20:1--20:52},
  year         = {2010},
  url          = {https://doi.org/10.1145/1734213.1734214},
  doi          = {10.1145/1734213.1734214},
  bibsource    = {dblp computer science bibliography, https://dblp.org}
}

@article{DBLP:journals/rsa/GabizonS12,
  author       = {Ariel Gabizon and
                  Ronen Shaltiel},
  title        = {Increasing the output length of zero-error dispersers},
  journal      = {Random Struct. Algorithms},
  volume       = {40},
  number       = {1},
  pages        = {74--104},
  year         = {2012},
  url          = {https://doi.org/10.1002/rsa.20359},
  doi          = {10.1002/RSA.20359},
  bibsource    = {dblp computer science bibliography, https://dblp.org}
}

@article{DBLP:journals/jcss/NisanW94,
  author       = {Noam Nisan and
                  Avi Wigderson},
  title        = {Hardness vs Randomness},
  journal      = {J. Comput. Syst. Sci.},
  volume       = {49},
  number       = {2},
  pages        = {149--167},
  year         = {1994},
  url          = {https://doi.org/10.1016/S0022-0000(05)80043-1},
  doi          = {10.1016/S0022-0000(05)80043-1},
  bibsource    = {dblp computer science bibliography, https://dblp.org}
}

@inproceedings{DBLP:conf/stoc/ImpagliazzoW97,
  author       = {Russell Impagliazzo and
                  Avi Wigderson},
  editor       = {Frank Thomson Leighton and
                  Peter W. Shor},
  title        = {\emph{P = BPP} if \emph{E} Requires Exponential Circuits: Derandomizing
                  the {XOR} Lemma},
  booktitle    = {Proceedings of the Twenty-Ninth Annual {ACM} Symposium on the Theory
                  of Computing, El Paso, Texas, USA, May 4-6, 1997},
  pages        = {220--229},
  publisher    = {{ACM}},
  year         = {1997},
  url          = {https://doi.org/10.1145/258533.258590},
  doi          = {10.1145/258533.258590},
  bibsource    = {dblp computer science bibliography, https://dblp.org}
}

\appendix

\section{Proof of \texorpdfstring{\Cref{lem: blum gcd}}{the Lemma on Blum Integers}}\label{sec: appendix gcd}

In this appendix, we prove \Cref{lem: blum gcd}. Let $x:=2^{\lambda/2}$ and
\[
    \mathcal{S}(x):=\{p\le x:p\text{ is prime and }p\equiv 3\pmod 4\},
    \qquad M:=|\mathcal{S}(x)|.
\]
Thus, $\BlumGen(1^\lambda)$ samples $P,Q$ independently and uniformly from $\mathcal{S}(x)$, conditioned on $P\ne Q$, and outputs $N=PQ$.

Recall that the logarithmic integral function $\mathrm{li}(x):=\int_0^x(\ln t)^{-1}\mathrm{d}t=(1+o(1))\cdot \frac{x}{\ln x}$. We use the following standard form of the Siegel-Walfisz theorem~\cite[Corollary~11.21]{MV07}.

\begin{proposition}[Siegel-Walfisz]\label{prop: siegel walfisz}
For every constant $A>0$, there is a constant $c>0$ such that, uniformly over all integers $q\le(\ln y)^A$ and all $a\in\bbZ_q^\times$,
\[
    \#\{p\le y:p\text{ is prime and }p\equiv a\pmod q\}
    =\frac{\operatorname{li}(y)}{\varphi(q)}
    +O_A\bigl(y\exp(-c\sqrt{\ln y})\bigr).
\]
\end{proposition}

\lemblumgcd*

\begin{proof}
Let $P,Q$ be independent uniform elements of $\mathcal{S}(x)$ and put $N:=PQ$. By \Cref{prop: siegel walfisz} with $A=3$ and modulus $4$:
\begin{equation}\label{eq: blum prime count}
    M=\frac{\operatorname{li}(x)}{2}
    +O\bigl(x\exp(-c\sqrt{\ln x})\bigr)
    =\left(\frac12+o(1)\right)\frac{x}{\ln x}.
\end{equation}
For every odd prime $\ell$, define $r_\ell:=\Pr[\ell\text{ divides } N-1]$. Conditioning on $P$, the event $PQ\equiv1\pmod\ell$ is impossible when $P=\ell$; otherwise, it requires $Q$ to lie in one specified nonzero residue class modulo $\ell$. Hence
\begin{equation}\label{eq: blum residue reduction}
    r_\ell\le \max_{a\in\bbZ_\ell^\times}\Pr[Q\equiv a\pmod\ell].
\end{equation}

\medskip\noindent\emph{Upper Bounding $\sum r_\ell^2$.} Set $L:=(\ln x)^2$; we bound the sum of $r_\ell^2$ over all odd primes $\ell$ by splitting it into $\ell\le L$ and $\ell>L$. Fix an odd prime $\ell\le L$ and $a\in\bbZ_\ell^\times$. By the Chinese remainder theorem, the conditions $Q\equiv3\pmod4$ and $Q\equiv a\pmod\ell$ specify a unique reduced residue class $b$ modulo $4\ell$. Moreover, $\varphi(4\ell)=\varphi(4)\varphi(\ell)=2(\ell-1)$. Since $4\ell\le(\ln x)^3$ for all sufficiently large $x$, \Cref{prop: siegel walfisz} with $A=3$ gives
\[
    \#\{Q\in\mathcal{S}(x):Q\equiv a\pmod\ell\}
    =\frac{\operatorname{li}(x)}{2(\ell-1)}
    +O\bigl(x\exp(-c\sqrt{\ln x})\bigr).
\]
Since $\operatorname{li}(x)\sim x/\ln x$ and $\ell\le(\ln x)^2$, the error term divided by the main term is at most
\[
    O\left(\frac{(\ell-1)x\exp(-c\sqrt{\ln x})}{\operatorname{li}(x)}\right)
    =O\bigl((\ln x)^3\exp(-c\sqrt{\ln x})\bigr)=o(1).
\]
Similarly, the error in \eqref{eq: blum prime count} is $o(\operatorname{li}(x))$. We can therefore obtain
\begin{equation}\label{eq: blum small residue}
    \Pr[Q\equiv a\pmod\ell]
    =\frac{\frac{\operatorname{li}(x)}{2(\ell-1)}(1+o(1))}
           {\frac{\operatorname{li}(x)}2(1+o(1))}
    =\frac{1+o(1)}{\ell-1}.
\end{equation}
It follows from \eqref{eq: blum residue reduction} that
\begin{equation}\label{eq: blum small prime sum}
    \sum_{\substack{\ell\le L\\ \ell\text{ odd prime}}}r_\ell^2
    \le (1+o(1))\sum_{\substack{\ell\le L\\ \ell\text{ odd prime}}}\frac{1}{(\ell-1)^2}.
\end{equation}

For $\ell>L$, each residue class modulo $\ell$ contains at most $x/\ell+1\le 2x/L$ integers in $\{1,\dots,x\}$. Thus, by \eqref{eq: blum prime count} and \eqref{eq: blum residue reduction},
\[
    \max_{\ell>L}r_\ell
    \le \frac{2x/L}{M}
    =O\left(\frac{\ln x}{L}\right)
    =O(1/\ln x).
\]
Since $N-1<x^2$, at most $2\ln x/\ln L$ distinct primes greater than $L$ divide $N-1$. Consequently,
\[
    \sum_{\ell>L}r_\ell
    =\Ex\bigl[\#\{\ell>L:\ell\text{ is prime and }\ell\mid N-1\}\bigr]
    \le \frac{2\ln x}{\ln L}.
\]
Combining the two bounds above gives
\begin{equation}\label{eq: blum large prime sum}
    \sum_{\ell>L}r_\ell^2
    \le\left(\max_{\ell>L}r_\ell\right)\sum_{\ell>L}r_\ell
    =O\left(\frac1{\ln x}\cdot\frac{\ln x}{\ln L}\right)
    =O\left(\frac{1}{\ln L}\right)=o(1).
\end{equation}

\medskip\noindent\emph{Wrapping up.} Now let $N_1,N_2$ be independent copies of $N$ above. By the union bound and independence,
\[
    \Pr[\gcd(N_1-1,N_2-1)\text{ has an odd prime divisor}]
    \le\sum_{\ell\text{ odd prime}}r_\ell^2.
\]
It follows from \eqref{eq: blum small prime sum} and \eqref{eq: blum large prime sum} that 
\begin{equation}
    \limsup_{\lambda\to\infty} \sum_{\ell\text{ odd prime}}r_\ell^2 \le \sum_{\ell\text{ odd prime}}\frac{1}{(\ell-1)^2}\le \frac14\sum_{m=1}^\infty\frac1{m^2}<\frac{1}{4}\left(1+\sum_{m=2}^\infty\frac1{m(m-1)}\right)=\frac{1}{2}.\label{eq: limsup prime power}
\end{equation}
Finally, the factor pair in $\BlumGen(1^\lambda)$ is the pair $(P,Q)$ in the experiment above conditioned on $P\ne Q$. For two independently generated moduli, conditioning both pairs on distinctness changes the probability of any event by at most $1-(1-1/M)^2\le 2/M=o(1)$. Moreover, every such $N_i$ is congruent to $1$ modulo $4$, so $\gcd(N_1-1,N_2-1)$ is a power of two exactly when it has no odd prime divisor. Consequently, by \Cref{eq: limsup prime power},
\[
    \liminf_{\lambda\to\infty}
    \Pr[\gcd(N_1-1,N_2-1)\text{ is a power of two}] > \frac12.
\]
In particular, the probability is at least $1/2$ for all sufficiently large $\lambda$.
\end{proof}

\end{document}